\documentclass[aps,prx,superscriptaddress,reprint,floatfix,amsmath,amssymb,nofootinbib]{revtex4-2}
\usepackage{booktabs,graphicx,bm,xcolor}
\usepackage[colorlinks=true,allcolors=blue!45!black]{hyperref}
\newcommand{\norm}[1]{\left\lVert#1\right\rVert}
\newcommand{\arx}[1]{\href{https://arxiv.org/abs/#1}{arXiv:#1}}

\newcommand{\ket}[1]{|#1\rangle}
\begin{document}
\lefthyphenmin=2\relax
\righthyphenmin=3\relax
\title{Quantum query advantage for nonlinearly generated Navier--Stokes modes via dissipation-weighted Carleman linearization}
\author{Chuang-Chao Ye}
\author{Teng-Yang Ma}
\author{Meng-Han Dou}
\affiliation{Origin Quantum Computing Company Limited, Hefei, Anhui, 230026, P. R. China}
\author{Zhao-Yun Chen}
\email[Corresponding author: ]{chenzhaoyun@iai.ustc.edu.cn}
\affiliation{Institute of Artificial Intelligence, Hefei Comprehensive National Science Center, Hefei, Anhui, 230026, P. R. China}
\author{Guo-Ping Guo}
\affiliation{CAS Key Laboratory of Quantum Information, University of Science and Technology of China, Hefei, Anhui, 230026, P. R. China}
\affiliation{Institute of Artificial Intelligence, Hefei Comprehensive National Science Center, Hefei, Anhui, 230026, P. R. China}

\date{December 20, 2026}
\begin{abstract}
We study the cost of predicting a fluid mode that first appears after multiple nonlinear interactions. The target is a signed low-frequency vorticity coefficient at a fixed time for small-data Fourier--Galerkin Navier--Stokes dynamics in two and three dimensions. On specified sequences of $n$-site grids, at shrinking absolute tolerance $\epsilon\ge n^{-1/2}$, the optimal coherent and randomized point-query counts are $\Theta(1/\epsilon)$ and $\Theta(1/\epsilon^2)$. A dissipation-weighted Carleman construction uses $\widetilde O(1/\epsilon)$ additional gates with normalization bounded jointly in grid size and truncation degree. For a known reference mode, independent amplitude-state copies require $\Theta(1/\epsilon^2)$. On a separate family with unknown phase, the exact uniform approximation degree in the initial sample values diverges. Yet two initial Fourier coefficients suffice for prediction on that family. This distinction separates nonlinear approximation degree from the cost of acquiring data. The query advantage assumes coherent sample access and does not establish faster propagation given spectral data.

\end{abstract}
\maketitle
\emergencystretch=1.3em
\section{Introduction}

The information needed to predict a low Fourier mode of a viscous flow depends on how strongly the higher modes of the initial field affect its evolution. For the heat equation each Fourier coefficient evolves independently. For an incompressible fluid, two rapidly decaying modes can interact before viscosity damps them. The resulting low-frequency signal can survive until the observation time. Its size determines which accuracy and input model make the distinction computationally meaningful.

We study one deterministic trajectory with initial data given at grid sites. Both computers can request the value at any site. The quantum computer can also request values in superposition. We account for preparing the input from this interface, evolving the nonlinear field and estimating a signed, unnormalized Fourier coefficient. The benchmark for the lower bound includes adaptive randomized algorithms that need never construct a flow field. Thus a fast classical way to compute the statistic directly is a legitimate competitor.

\emph{Convergence of Carleman linearization.}
Carleman linearization~\cite{carleman} replaces a nonlinear equation by coupled linear equations for powers of the state. Finite-section analysis gives explicit error bounds under suitable stability or time restrictions~\cite{forets,amini}. Liu \emph{et al.} coupled such a truncation to a quantum linear solver and identified a sufficient smallness condition and a complementary worst-case obstruction~\cite{liu}. Subsequent results exploit maximum principles~\cite{an}, improved differential-equation solvers~\cite{krovi}, and rescaling~\cite{costa}. Li and An give fast-forwarded algorithms for weak time-dependent quadratic dynamics~\cite{lian}. Jennings \emph{et al.} showed how the metric enters the sufficient condition~\cite{jennings}. In the unforced quadratic equation $\dot u=Au+B(u\otimes u)$ their scalar comparison takes the form
\begin{equation}
 R_P=\frac{\norm{B}_{P\otimes P\to P}\norm{u_0}_P}{-\mu_P(A)},
 \qquad \mu_P(A)<0 .
 \label{eq:RP}
\end{equation}
Here $\norm{x}_P^2=x^\dagger P x$ for $P\succ0$, and $\mu_P$ is the induced logarithmic norm. Resolution dependence of scalar criteria has already been analyzed in fluid discretizations~\cite{gconde,hp}. On a Fourier grid the fastest transport and the weakest damping can occur at very different wave numbers. We show that even optimizing Eq.~(\ref{eq:RP}) over all linear metrics at the origin cannot certify our hard instances. Pivot shifts~\cite{pivot}, multiple coordinate charts~\cite{charts} and nonresonance estimates~\cite{wu} remain outside this comparison.

The appropriate analytical setting has a history in moment equations for fluids~\cite{fur1,fur2,chen} and in work on unbounded generators~\cite{unbounded}. In particular, Heinzelreiter and Pearson connect a tensor energy bound to coercivity and discretization-independent convergence for parabolic problems~\cite{hp}. Their analysis already includes degree-independent coupling estimates and, under additional assumptions, an infinite time horizon. Appendix~\ref{app:cutoff} identifies the tensor norm in their assumption (A4) and gives sharp cutoff behavior on a periodic box. Our question is whether a bound that respects the dissipations of the interacting modes can also normalize a quantum circuit. An operator with small norm may still be costly to encode.

\emph{Observables in nonlinear flows.}
In lattice Boltzmann formulations, collision and streaming play different roles in the hierarchy~\cite{itani}. Low orders can work accurately after a change of physical variables~\cite{potential}. Bosonic collision algorithms~\cite{qalb}, Carleman lattice circuits~\cite{clb,three,access} and local multistep schemes~\cite{local} illustrate the tradeoffs between locality, number of registers and success probability. Forced and freely decaying tests from the Succi group show the importance of the observable and time interval~\cite{steady,vortex}. Recent observable-specific bounds trace the feedback of omitted degrees~\cite{boreale}. Here the measured mode is absent initially and can be inaccessible to \emph{every} fixed truncation below a prescribed degree. We work with a continuous-time velocity hierarchy. Lattice collision and streaming would require their own stability proof.

\emph{Origins of the query advantage.}
Preconditioned matrix functions~\cite{tong,lapworth}, dissipative linear evolution~\cite{fast}, and multilevel estimation~\cite{li} offer ways to reduce the cost of stiffness. Pandita \emph{et al.} treat Burgers and two-dimensional vorticity equations and discuss amplitude estimation of scalar observables~\cite{dyson}. Das \emph{et al.} exploit termination of the unforced resolvent expansion and coherent contour evaluation~\cite{contour}. Their Theorem 41 and Eq.~(40) control grid dependence at fixed degree by weighted address unpreparation. A factorial in the degree remains in that schedule. We combine a squared resolvent with tensor legs selected according to their own dissipation. The resulting homogeneous block scales are summable uniformly in the grid. Appendix~\ref{app:burgers} also applies the construction to the periodic Burgers stencil of Ref.~\cite{contour}, expanded about a known mean. Our bound concerns unnormalized amplitudes. Preparation of a normalized final state can incur a separate cost.

End-to-end analysis of lattice flows has found possible advantages in restricted accuracy regimes~\cite{fluid}. For a weakly nonlinear kinetic plasma, Berntson \emph{et al.} use the full Carleman history to estimate an averaged energy~\cite{plasma}. Sensitivity can also impose severe costs~\cite{lewis}. In particular, lower bounds for KdV and Euler dynamics from copies of initial states~\cite{ameri} concern a different input resource, target and time limit. Ye, Ma and Chen~\cite{ye} derive copy bounds for nonlinear energy transfer on a three-dimensional family. Section~\ref{sec:copy} makes a copy comparison for our terminal detector with a known reference mode. Quantum integration and differential-equation complexity have long used query reductions~\cite{novak,kacewicz,heat}. Here the generator is known and the unknown information lies in the initial samples. The key test is whether this resource advantage can survive even when every fixed Carleman order eventually predicts zero. A classical lower bound for the mean of hidden signs transfers to a fluid only if the measured signal survives in the \emph{exact} nonlinear solution. We prove this using a decaying shear, a sequence of mode transfers and an energy estimate. Theorem 6 goes further. By varying a common phase, we determine the least degree of \emph{any} uniform polynomial predictor on one family. We then exhibit a shortcut for the same family given two spectral coefficients. High approximation degree and high computational cost have different meanings here.

\section{A common input and a fixed output}
\label{sec:task}
Use the periodic box $[0,2\pi]^d$, $d=2,3$, with normalized volume measure, viscosity one, and no forcing. Let $L=2N+1$, $n=L^d$, and $\mathcal K_N=\{k:0<|k|_\infty\le N\}$. We use the exact, unaliased Galerkin convolution
\begin{equation}
 \dot u_k=-|k|^2u_k-iP_k\sum_{p+q=k}(k\cdot u_p)u_q ,
 \quad P_k=I-kk^\top/|k|^2 .
 \label{eq:ns}
\end{equation}
Both inputs to the sum belong to $\mathcal K_N$. Coefficients obey the reality condition. In two dimensions we append a zero third coordinate where needed.

At grid sites $x_j=2\pi j/L$ a real array $a_j$ satisfies $|a_j|\le M=1/64$. The data specify
\begin{align}
 \widehat a_k&=\frac1n\sum_j a_j e^{-ik\cdot x_j},
 &u_k(0)&=\frac{i k\times e_3}{|k|^2}\widehat a_k .
 \label{eq:input}
\end{align}
In two dimensions this is Biot--Savart inversion of the mean-free vorticity. In three dimensions the input vorticity is the solenoidal projection of $a e_3$. The initial vertical velocity vanishes, but dependence on the third coordinate is allowed. In either case $\|u(0)\|_{\dot H^1}\le M$ by Parseval. This bounded scalar input avoids a free state-preparation oracle and fixes the Fourier normalization.

One query returns the index of a uniform bin of $a_j/M$ in $[-1,1]$, with $b_{\rm in}$ bits and fixed ties. The midpoint error is at most $2^{-b_{\rm in}}$. A coherent query XORs this string into a target register. A controlled query can compute, conditionally copy and uncompute the string in two calls. Both are charged. A precision $b_{\rm in}=O(\log(n/\epsilon))$ suffices. The lower bound allows exact classical values. It even allows the quantum algorithm to know the two possible values at each address of the fixed-shear family. Circuit costs exclude building the value oracle from a classical list. The comparison applies to a preexisting coherent data interface or an input evaluated reversibly on request.

Fix $k_*=(1,1,0)$ and time $T=1$. The task is to output, within additive error $\epsilon$ and with probability at least $2/3$,
\begin{equation}
 J(a)=\operatorname{Re}\big[i(k_*\times u_{k_*}(1))_3\big].
 \label{eq:Jnew}
\end{equation}
This is the real part of a norm-one linear functional in the ambient complex coordinates $v_k=|k|u_k$. No division by a decaying final norm is used. Define $J_j$ as the degree-$j$ contribution obtained by Taylor expansion in an overall initial amplitude at zero. We use the first block of the ordinary unforced Carleman truncation, which sums exactly the contributions through its degree. This follows because sector $j$ starts at amplitude degree $j$, so terms discarded at the upper boundary cannot affect lower powers~\cite{contour}.

\textbf{Theorem 1 (query separation).}
Fix $d\in\{2,3\}$ and an integer $r\ge2$. Let $m$ tend to infinity and let $g\ge m$ be any odd integer. For a sufficiently large odd integer $p$, put
\begin{align}
 h&=(2r+1)p,\quad L=hg,\quad B_0=m^d,\nonumber\\
 \epsilon_{m,p}&=c_r p^{-(3r-2)}B_0^{-1/2} .
 \label{eq:precision}
\end{align}
Here $c_r>0$ is independent of $m,p$. The number $B_0$ counts independent signs in the proof, while $g$ controls spatial oversampling. The algorithm has no need to identify the signs. Take $p$ fixed or growing at most polylogarithmically in $m$. The following query bounds hold even on the subclass where
\begin{equation}
 \widehat a_k=0\ \ (|k|_\infty<p-1),\qquad J_j=0\ \ (j<r).
 \label{eq:gap}
\end{equation}
At tolerance $\epsilon_{m,p}$ every randomized classical algorithm requires $\Omega_r(B_0)$ queries and every quantum algorithm requires $\Omega_r(\sqrt{B_0})$. A randomized algorithm for all inputs uses $O(\min\{n,\epsilon^{-2}\})$ queries. A quantum algorithm for \emph{all} arrays in Eq.~(\ref{eq:input}) uses $O(1/\epsilon)$ queries and $\widetilde O(1/\epsilon)$ additional gates, with polylogarithmic workspace in $n/\epsilon$. Tildes suppress logarithms in $n$ and inverse precision.

In particular, for fixed sufficiently large $p$ and $\epsilon\to0$ on these grids, the optimal classical and quantum query counts satisfy
\begin{align}
 C_{\rm ran}&=\Theta_r(\min\{n,\epsilon^{-2}\}),\nonumber\\
 Q_{\rm coh}&=\Theta_r(\epsilon^{-1})
 \quad\text{when }\epsilon\ge n^{-1/2}.
 \label{eq:optimal}
\end{align}
The constants here also depend on fixed $p$. At $\epsilon=\Theta(n^{-1/2})$ the counts are $\Theta(n)$ and $\Theta(\sqrt n)$. Taking $g=m$ odd and $p$ of order $\log m$ at tolerance $\epsilon_{m,p}$ gives $\widetilde\Theta(n)$ and $\widetilde\Theta(\sqrt n)$ even with a growing initial spectral gap. These constants may depend strongly on $r$. Corollary 5 separately controls growing orders, reaching a necessary degree within a factor $O(\log\log(1/\epsilon))$ of our sufficient order. One may use $c_r=B_c(A_c/2)^{r-1}e^{-2}/[2(r-1)((r-1)!)^2]$ with $A_c=B_c=1/128$ below.

\emph{Scope.} The time, viscosity and readout wave number stay fixed. Equation~(\ref{eq:optimal}) varies the number of hidden signs at a given grid size, whereas Eq.~(\ref{eq:precision}) specifies the tolerance of one hard construction and can lie below $n^{-1/2}$. This is a query and additional-gate upper bound against a query lower bound for every classical method. It assumes both inputs are available on request. An $\Omega(n)$ memory build for a single use would remove the sublinear total cost in the table. Each instance is a single initial field. Input distributions enter only in the proof of the worst-case lower bound.

\begin{table}[tbp]
\caption{One detector with different input resources. Rates hold at fixed sufficiently large $p$ for $\epsilon\to0$, $\epsilon\ge n^{-1/2}$, under Eqs.~(\ref{eq:gap}) and (\ref{eq:anchor}). The two query rows remain valid without the reference coefficient.}
\label{tab:access}
\begin{ruledtabular}
\begin{tabular}{lll}
Resource&Optimal count&At $\epsilon=n^{-1/2}$\\
\hline
Randomized value queries&$\Theta(\epsilon^{-2})$&$\Theta(n)$\\
Coherent value queries&$\Theta(\epsilon^{-1})$&$\Theta(\sqrt n)$\\
Amplitude-state copies&$\Theta(\epsilon^{-2})$&$\Theta(n)$\\
\end{tabular}
\end{ruledtabular}
\end{table}

\section{Dissipation in the interacting directions}
Here is the analytic step in the upper bound of Theorem 1. We allow a constant source to delineate the scope of the criterion. The query separation uses only the unforced case. Work in Euclidean coordinates with induced Hilbert tensor operator norms. The letter $u$ denotes the state after any indicated metric change. We consider
\begin{align}
 \dot u&=Au+B(u\otimes u)+f, \\
 D&=-(A+A^\dagger)/2\succeq\delta I,\qquad \delta>0 .
\end{align}
Here $A,B,f$ are constant. Replace $B$ by its restriction after orthogonal symmetrization of its two inputs, which leaves the vector field unchanged. A Lyapunov change of variables $v=P^{1/2}u$ is permitted before applying the result, provided all data, norms, and readout are transformed consistently. Define
\begin{align}
 \overline D_2&=(D\otimes I+I\otimes D)/2,\\
 b&=\norm{D^{-1/2}B\overline D_2^{-1/2}},&
 g&=\norm{D^{-1/2}f}/\sqrt\delta,\nonumber\\
 q(r)&=br+g/r .\label{eq:direction}
\end{align}
The normalization of a coupling uses both its output dissipation and the mean dissipation of the two input legs. It always yields $b\leq\norm{B}/\delta$ and $g\leq\norm{f}/\delta$. The inequality $b\le b_*$ is equivalent to $B^\dagger D^{-1}B\preceq b_*^2\overline D_2$ by congruence. Local structure can make this test substantially cheaper than forming any lift.

\textbf{Theorem 2 (uniform finite sections).}
Suppose there exist $0<M<s$ with
\begin{equation}
 \norm{u(0)}\leq M,\quad q(M)<1,\quad
 \kappa=1-q(s)>0. \label{eq:test}
\end{equation}
Let $G_K$ denote the finite Carleman generator on the direct sum of symmetric sectors with coordinates
\begin{equation}
 y_k=\frac{u^{\otimes k}}{\sqrt{k}\,s^k},\qquad 1\le k\le K .
\end{equation}
Keep $f/s$ as a source in sector one and omit sector $K+1$. Write $\widehat u_K=s\widehat y_1$ for the physical output with exact initial sectors. Then
\begin{align}
 \norm{e^{tG_K}}&\le e^{-\kappa\delta t},\nonumber\\
 \sup_{t\ge0}\norm{u(t)-\widehat u_K(t)}
   &\le C (M/s)^K,\label{eq:bound}\\
 C&=\frac{bs}{\sqrt\kappa}
 \left(\frac{M^2}{1-bM}+
 \frac{g^2}{\kappa(1-bM)^2}\right)^{1/2}.\nonumber
\end{align}
For $b>0$ the scale test is feasible precisely when $4bg<1$ and $\norm{u(0)}<r_+=(1+\sqrt{1-4bg})/(2b)$. Indeed, $q(r)<1$ holds strictly between the two roots, with the smaller root zero when $g=0$. This equivalence concerns the test alone. For $b=0$ the first sector is exact.

\textit{Proof.} Write $m=\norm{u}$ and $E=u^\dagger D u$. Cauchy--Schwarz and $\norm{\overline D_2^{1/2}u^{\otimes2}}=m\sqrt E$ give
\begin{equation}
 \tfrac12(m^2)'\leq -(1-bm) E+g\sqrt{\delta E}.
 \label{eq:energy}
\end{equation}
At $m=M$ the right side is at most $-[1-q(M)]E<0$. The ball is invariant and the solution is global.

On sector $k$ put $D_k=\sum_{j=1}^k D^{(j)}$ and $E_k(v)=\langle v_k,D_k v_k\rangle$. For a symmetric vector, the energy on any one leg is $E_k/k$. The same identity holds for the average on two distinct legs. Differentiation gives an upper block acting by $B$ on two legs followed by orthogonal symmetrization, with coefficient $s\sqrt{k(k+1)}$. Its bilinear form between sectors $k$ and $k+1$ is bounded by
\begin{equation}
 sb\sqrt{k(k+1)}\sqrt{E_k/k}\sqrt{E_{k+1}/(k+1)}
 =sb\sqrt{E_kE_{k+1}}.
\end{equation}
The lower block from sector $k-1$ inserts $f$ with coefficient $\sqrt{k(k-1)}/s$. Pair the insertion with $D^{-1/2}f$ and use $\norm{v_{k-1}}\leq\sqrt{E_{k-1}/[(k-1)\delta]}$ on the remaining legs. This gives $(g/s)\sqrt{E_kE_{k-1}}$. The linear diagonal contributes $-\sum_k E_k$. Summing adjacent products and using $2ab\le a^2+b^2$ yields
\begin{equation}
 \operatorname{Re}\langle v,G_Kv\rangle\leq-\kappa\sum_{k=1}^K E_k(v)
 \le -\kappa\delta\norm v^2 .
 \label{eq:numerical}
\end{equation}
The semigroup bound follows. No decay estimate on the full unsymmetrized complement has been assumed.

For the error $e=(y_1,\ldots,y_K)-\widehat y$, only the omitted upper block remains as a source. Applying the previous bound with Young's inequality gives
\begin{equation}
 (\norm e^2)'\leq-\kappa\delta\norm e^2+
  \frac{(bs)^2}{\kappa}E_{K+1}(y).
\end{equation}
Exactly $E_{K+1}(y)=s^{-2}(m/s)^{2K}E$. Set $c=1-bM>0$. Eq.~(\ref{eq:energy}) gives $(m^2)'\leq-c E+g^2\delta/c$. Integrating against $w(t')=e^{-\kappa\delta(t-t')}$ over $[0,t]$ and using
$-\int_0^t w(m^2)'\,dt'\leq M^2$ by parts, we obtain
\begin{equation}
 \int_0^t w E\,dt'\le M^2/c+g^2/(\kappa c^2).
\end{equation}
Since $e(0)=0$ and the output error is bounded by $s\norm e$, this proves Eq.~(\ref{eq:bound}).\hfill$\square$

For a fixed feasible pair an absolute tolerance $\epsilon$ follows by taking $K\ge\max\{1,\lceil\log(C/\epsilon)/\log(s/M)\rceil\}$ for $C>0$. As the interval collapses, the prefactor and the inverse logarithmic gap can both grow.

\subsection{Comparison with the scalar criterion}
Fix $P$ and apply Theorem 2 after the change of variables above, with $\delta=-\mu_P(A)$. For $m_0=\norm{u_0}_P>0$ the scalar sufficient condition of the form in Ref.~\cite{jennings}, Eq.~(3.16), implies
\begin{equation}
 q(m_0)\le
 \frac{\norm{B}_{P\otimes P\to P}m_0+\norm{f}_P/m_0}{\delta}<1 .
\end{equation}
By continuity $M=m_0$ and some $s>M$ then work. The proof of Theorem 2 also allows $M>m_0$ when forcing dominates at the initial scale. All comparisons below keep the equilibrium origin fixed in the unforced system.

There is a partial converse for stability of the lift. Put $\mathcal D=\bigoplus_{k=1}^K D_k$ and $\widetilde B=D^{-1/2}B\overline D_2^{-1/2}$. For $f=0$, the Hermitian part of $\mathcal D^{-1/2}G_2\mathcal D^{-1/2}$ equals
\begin{equation}
 \begin{pmatrix}-I&s\widetilde B/2\\
 s\widetilde B^\dagger/2&-I\end{pmatrix}.
\end{equation}
The largest eigenvalue is $-1+sb/2$ since $D_2=2\overline D_2$. Thus $sb\le 2$ is necessary for dissipativity even at order two. Conversely $sb<1$ suffices at all orders by Eq.~(\ref{eq:numerical}), independently of initial data. For a sequence of unforced systems, bounded $b$ is therefore equivalent to the existence of \emph{some} common $s>0$ and $\kappa>0$ with $\operatorname{Re}\langle v,G_Kv\rangle\le-\kappa\langle v,\mathcal D v\rangle$ for every system and order. A given initial field must still fit inside the scale for the approximation estimate. This equivalence is specific to the stated sector weights.

\section{Coherent estimation at linear inverse precision}
\label{sec:upper}
We prove the upper bound of Theorem 1. Let $A=-D$ with $D\succ0$ diagonal, take $f=0$, and use $v$ for the physical vector in energy coordinates. Assume a unitary whose designated block is the column $v(0)/M$ and a unit detector. For the present problem, uniform site preparation, a value query, a signed controlled rotation and an inverse query give the amplitudes $a_j/(M\sqrt n)$ on a success flag. The normalized Fourier transform~\cite{qft} produces $\widehat a_k/M$. Apply the vector multiplier $i k\times e_3/|k|$, keeping the zero mode and any unused amplitude in failure flags. This prepares exactly the required subnormalized column up to the chosen rounding. Its norm need never be learned.

\subsection{A normalized interaction at every degree}
In the $\dot H^1$ metric put $\widetilde B=D^{-1/2}B\overline D_2^{-1/2}$ as in Eq.~(\ref{eq:direction}). For a unit transverse output direction, the angular contraction for a pair $p+q=k$ has norm at most one after the derivative factor $|k|$ is removed. The remaining weight obeys
\begin{equation}
 \frac{\sqrt{2}|k|}{|p||q|\sqrt{|p|^2+|q|^2}}\le\frac{2}{|p||q|}.
\end{equation}
Distinct output wave vectors use disjoint sets of input pairs. Cauchy--Schwarz therefore gives
\begin{equation}
 b^2\le4\sup_k\sum_{p+q=k}\frac{1}{|p|^2|q|^2}
 \le 4\sum_{p\ne0}|p|^{-4}<14^2 .
 \label{eq:14}
\end{equation}
The shell $|p|_\infty=l$ contains at most $26l^2$ sites, giving the last inequality from $104\sum_{l\ge1}l^{-2}<196$. With $M=1/64$ the choice $s=2M$ in Theorem 2 gives a geometric bound uniform in $N$. In particular the ordinary finite sections converge. Appendix~\ref{app:cutoff} resolves the threshold for general power weights.

A block encoding of $\widetilde B$ at scale $\beta=16$ to arbitrary normalized error $\eta$ costs $\operatorname{polylog}(N/\eta)$ gates, with no input queries. Appendix~\ref{app:row} gives a direct construction by projecting either input address onto a weighted state. A small matrix norm alone would not establish this property.

For circuit algebra we can change the sector scale to $s=M$ after establishing convergence at $2M$. This is a similarity on each finite section. Use $w_j=v^{\otimes j}/(\sqrt j M^{j-1})$ and write
\begin{align}
 \mathcal D&=\bigoplus_j D_j, &
 E&=\mathcal D^{-1/2}(G+\mathcal D)\mathcal D^{-1/2}.
\end{align}
Here $G$ is the finite linear generator in $w$ variables. Its normalized interaction has a single upper block diagonal. We exhibit a scale $\theta=M\beta=1/4$ for each $E_{j,j+1}$, independent of $j$. Let $\Pi_j$ be the symmetric projector. For $j\ge a$ and $a=1,2$ define the maps
\begin{equation}
 V_{j,a}=\sqrt{j}\left(\frac{\sum_{l=1}^a D^{(l)}}{a D_j}\right)^{1/2}\Pi_j .
 \label{eq:mark}
\end{equation}
Fractions involve commuting operators. On symmetric inputs each map is an isometry, since the expectation of $D^{(l)}/D_j$ equals $1/j$. Direct substitution gives
\begin{equation}
 E_{j,j+1}= M V_{j,1}^\dagger(\widetilde B\otimes I)V_{j+1,2}.
 \label{eq:join}
\end{equation}
The two square-root factors give precisely the coefficient $\sqrt{j(j+1)}$ in the generator. In an implementation the following construction avoids paying that coefficient as a normalization.

For diagonal entries $d_1,\ldots,d_j$, prepare a label for a subset $S$ of $a$ legs with probability
\begin{equation}
 \frac{j\sum_{l\in S}d_l}{a \binom{j}{a}\sum_l d_l}.
\end{equation}
Permute the selected legs to the front, in a fixed order, and project the label on the uniform superposition. On a symmetric vector all the permuted copies have the same amplitudes, and the common selected weight now refers to the first $a$ positions. Summing gives Eq.~(\ref{eq:mark}). Precompose with $\Pi_j$, obtained by averaging permutation unitaries using reversible permutation labels. This realizes the zero extension off the symmetric subspace. The preparation involves at most $j^2$ subsets, and a uniform permutation can be prepared by successive uniform insertions. Both cost polynomially in $j$ and the register size. Projections throughout are matrix blocks of unitaries and are never measured between operations.

\subsection{A bounded integral for one homogeneous contribution}
For each degree $l$ work with the lift ending at $l$. Define $z=1+i\xi$ and commuting diagonal contractions
\begin{align}
 F&=[T\mathcal D(zI+T\mathcal D)^{-1}]^{1/2},\nonumber\\
 J_\xi&=[|z|(zI+T\mathcal D)^{-1}]^{1/2},
 \qquad X=F E F .
\end{align}
Take the principal square roots. The exact shifted inverse satisfies
\begin{equation}
 Y=|z|(zI-TG)^{-1}=J_\xi\sum_{a=0}^{l-1}X^aJ_\xi .
\end{equation}
This follows by factoring the shifted operator on both sides by $(zI+T\mathcal D)^{1/2}$ and using strict upper triangularity. The Laplace transform of $t e^{tTG}$ is $(zI-TG)^{-2}$. Inverting at $t=1$ gives
\begin{equation}
 e^{TG}=\frac{e}{2}\mathbb E_{\xi\sim{\rm Cauchy}(0,1)}
 \left[e^{i\xi}Y^2\right].
 \label{eq:square}
\end{equation}
The square supplies the Cauchy density exactly. In particular the integral is absolutely convergent. There is no time grid and no conditioning on a final history register.

From sector $l$ to sector one precisely $l-1$ interactions occur. For $Z=X/\theta$, write $[\,\cdot\,]_{1l}$ for this block. Its normalized integrand is the contraction
\begin{equation}
 U_l(\xi)=\frac{e^{i\xi}}{l}
 \sum_{a=0}^{l-1}
 \big[J_\xi Z^a J_\xi^2 Z^{l-1-a}J_\xi\big]_{1l}.
 \label{eq:split}
\end{equation}
The sum is implemented with a uniformly prepared split index and distinct block ancillas. Every path uses the same sequence of sector transitions, and the split chooses where to insert $J_\xi^2$. If $u=v(0)/M$, then $w_l(0)=M u^{\otimes l}/\sqrt l$. For the detector $\ell$ and the physical degree-$l$ contribution,
\begin{align}
 J_l &= W_l \operatorname{Re}\mathbb E_\xi
   \langle\ell,U_l(\xi)u^{\otimes l}\rangle,\nonumber\\
 W_l&=(e/2)M\sqrt l\,\theta^{l-1}.
 \label{eq:weight}
\end{align}
Thus $|J_l|\le W_l$ directly. Together with convergence of the first block this bounds the true nonlinear tail. The test uses $l$ independent applications of the input circuit, including their failure flags. No normalized tensor powers of unknown states are requested.

The same construction, with the detector omitted, gives a block preparing the degree-$l$ column at scale $W_l$. A coherent sum over $1\le l\le K$ with label probabilities proportional to $W_l$ therefore represents the truncated first block with scale
\begin{equation}
 \Lambda_K=\sum_{l=1}^K W_l\le eM/[2(1-\theta)^2].
 \label{eq:uniform}
\end{equation}
Pad the unused registers with zeros and unprepare the degree label on success. One invocation uses at most $K$ controlled column calls and polynomial work in $K$ and address precision. The bound is uniform in both $N$ and $K$. The success probability for a normalized state would still contain the squared output norm divided by $\Lambda_K^2$. For the signed statistic we can do better in input calls by estimating the degrees separately.

\subsection{Precision allocation and query count}
Choose $K=O(\log(2+M/\epsilon))$ so $\sum_{l>K}W_l\le\epsilon/3$. For $1\le l\le K$ allocate error $\epsilon_l=\epsilon/(4l^2)$ and failure probability $1/(8l^2)$. Their sums, with the tail included, suffice. Skip terms with $W_l\le\epsilon_l$. For the others put $\tau_l=\epsilon_l/W_l$. We describe how to implement the expectation in Eq.~(\ref{eq:weight}) coherently to normalized error at most $\tau_l/2$.

Prepare a uniform binary register of midpoints $x\in(0,1)$ and compute $\xi=\tan(\pi(x-1/2))$. Set the success block to zero outside $a\le x\le 1-a$ for a dyadic power $a\in[\tau_l/128,\tau_l/64]$. This loses mass at most $\tau_l/32$ and leaves $|\xi|\le R=O(1/\tau_l)$. The cutoff comparison uses the binary address directly.

On the retained interval, $F,J_\xi$ and the phase have uniformly bounded derivatives in $\xi$, by their scalar formulas and $|z+Td|\ge|z|\ge1$. Products of contractions give an $O(l)$ Lipschitz bound. The tangent derivative on this interval is $O(1+R^2)$. Hence $O(l(1+R^2)/\tau_l)$ equal subintervals, rounded up to a power of two with a large constant, suffice, including at most two boundary bins. This costs logarithmically many bits. Unpreparing the midpoint register forms the average as a block. Arithmetic and block errors can be taken below a constant times $\tau_l$ divided by the number of elementary blocks in one test. To avoid ill conditioning of the input rotation near unity, approximate the signed input to $O((\tau_l/l)^2)$, which bounds even the complementary amplitude error by $O(\tau_l/l)$. These choices cost only polylogarithmic precision. All costs here refer to fixed physical parameters and $T=1$.

A Hadamard test performed coherently maps the real normalized matrix element to a probability with offset $1/2$ and slope $1/2$. Amplitude estimation and median boosting~\cite{ae} cost $O(\tau_l^{-1}\log(2l))$ uses of this test and its inverse. Estimate the probability of the synthesized test using its exact circuit adjoint. The block approximation contributes one bias to this probability. Controlled elementary operations needed by the outer estimation can be synthesized to error below a small fraction of the failure budget divided by their total count, taking a constant-factor reserve in the confidence boost. A union bound suffices. The total number of value queries is bounded by
\begin{equation}
 O\left(\frac{M}{\epsilon}
  \sum_{l\ge1} l^{7/2}\log(2l)\theta^{l-1}\right)
 =O(M/\epsilon).
 \label{eq:oracle}
\end{equation}
A trivial zero output suffices for tolerances above the sum of all weights. Additional gates are polynomial in $l,\log(n/\epsilon)$ per test. Uniform phase arithmetic, reversible address arithmetic, and the padded Fourier and permutation registers all have polylogarithmic cost at $l\le K$. Reusing space between degrees gives the claimed workspace. For example, $K$ padded wave-number registers take $O(K\log N)$ qubits in fixed dimension. Additional permutation, arithmetic, signal and precision registers enter the stated workspace bound. The sum in Eq.~(\ref{eq:oracle}) explains why the logarithmic truncation order does not multiply the leading input query count. Measurements occur only for final scalar estimates.

The same scaling extends to other unforced systems with positive diagonal damping given efficient reversible evaluation of its spectrum, efficient controlled circuits and inverses for the input column, detector and two-leg encoding, polylogarithmic precision costs and $M\beta\le\theta_0<1$ with fixed margin. This is an upper-bound condition. The scalar $M$ must bound the amplitude of the input column, and all controls and inverses are charged. The classical comparison below uses specific properties of the fluid equation.

\section{An optimal randomized query bound}
\label{sec:classical}
To compare with schemes that never reconstruct the input, we give a randomized upper bound on the same data interface. It also explains the significance of increasing the required precision. In this section $\|u\|_j$ denotes the homogeneous $\dot H^j$ norm, with $\|u\|_0$ the physical $L^2$ norm.

\textbf{Lemma 3 (stability in a weaker norm).}
Solutions of Eq.~(\ref{eq:ns}) with initial $\dot H^1$ norms at most $M=1/64$ satisfy
\begin{equation}
 \|u(t)-v(t)\|_{-1}\le\|u(0)-v(0)\|_{-1}
 \qquad(t\ge0).
 \label{eq:stable}
\end{equation}
For a common initial field and its projection to cutoff $H<N$, the two corresponding nonlinear solutions differ in $\dot H^{-1}$ by at most $C M/(H+1)^2$, uniformly in time.

\textit{Proof.} Both solutions stay in the $\dot H^1$ ball by Theorem 2 and Eq.~(\ref{eq:14}). With pointwise tensor product, mean-zero $a,b$ obey
\begin{equation}
 \|a\otimes b\|_{L^2}\le C_d\|a\|_1\|b\|_1,
 \quad C_d^2=\sum_{k\ne0}|k|^{-4}<49 .
\end{equation}
Indeed, apply Cauchy--Schwarz to each convolution with weights $|p||q|$, bound $\sum_{p+q=k}|p|^{-2}|q|^{-2}$ by $C_d^2$, then sum over outputs. Test the difference equation for $e=u-v$ against $(-\Delta)^{-1}e$ and integrate by parts. Place the product bound on the undifferenced field and $\nabla(-\Delta)^{-1}e$, whose $\dot H^1$ norm is $\|e\|_0$. The two flux differences give
\begin{equation}
 \tfrac12(\|e\|_{-1}^2)' +\|e\|_0^2
 \le 2C_d M \|e\|_0^2 .
\end{equation}
This proves Eq.~(\ref{eq:stable}).

For different cutoffs put $w=(I-\Pi_H)u$ and $e=\Pi_Hu-v$. With $\lambda=1-2C_dM>0$ the same calculation gives
\begin{equation}
 \tfrac12(\|e\|_{-1}^2)' +\lambda\|e\|_0^2
 \le 2C_dM\|e\|_0\|w\|_0 .
\end{equation}
Now $e(0)=0$, $\|w\|_{-1}\le M/(H+1)^2$ and $\|w\|_0^2\le\|u\|_2^2/(H+1)^4$. In the $\dot H^1$ metric Eq.~(\ref{eq:energy}) yields $\int_0^\infty\|u\|_2^2dt\le M^2/[2(1-14M)]$. Young's inequality and integration prove the claim. \hfill$\square$

\emph{Sampler.} Select $S$ independent uniform sites. For each retained coefficient estimate $\widehat a_k$ by the sample average of $a_j e^{-ik\cdot x_j}$. Each variance is at most $M^2/S$. After Biot--Savart inversion the expected squared $\dot H^{-1}$ error is at most $C_d^2 M^2/S$, even though the coefficient errors are correlated. Project the estimate in this weak norm onto the closed convex ball of real transverse fields with $\dot H^1$ norm at most $M$. This cannot increase the distance to the true initial field. Apply Eq.~(\ref{eq:stable}) and $|\Delta J|\le |k_*|^2\|e\|_{-1}$. Markov's inequality gives constant success for $S=O(M^2/\epsilon^2)$, reserving a constant fraction of the error for finite precision and a deterministic ODE solve. Rounding the samples incurs at most $C_d M2^{-b_{\rm in}}$ additional initial weak error. Alternatively read all $n$ values. The total query cost is $O(\min\{n,\epsilon^{-2}\})$.

One may take $H=\min\{N,\lceil C'\sqrt{M/\epsilon}\rceil\}$ in this procedure by Lemma 3. The projection is a finite weighted least-squares problem with one quadratic constraint. Its multiplier is found by a scalar monotone search. All further arithmetic requires no additional input queries. We do not claim that the sampler's gate count equals its query bound. The deterministic sample rounding estimate follows also by Parseval for the full-grid strategy. The lower bound of Theorem 1 already allows such projection, variable cutoffs and unrestricted computation.

\section{A low mode with a hidden nonlinear signal}
\label{sec:hard}
We prove the lower bounds for the \emph{full} Galerkin equation. The central step is to control the terms that are nonlinear in the unknown part of the initial data. Simply encoding a hard mean in a coefficient of the initial grid would leave its contribution to the terminal output undetermined.

\subsection{A spectral gap and a selection rule}
Let $s=r-1$ in this section only. Write $e=(p,0,0)$, $k_j=(1-jp,1,0)$, so that $k_0=k_*$. Choose $A_c=B_c=1/128$. Partition each coordinate of $\{0,\ldots,g-1\}$ into $m$ consecutive intervals with lengths differing by at most one. Assign distinct labels to the $B_0=m^d$ product cells. For signs $z_b=\pm1$, write $Z_i=z_{b(i)}$ on cell $b(i)$. Set
\begin{equation}
 a_l=A_c\cos(e\cdot x_l)
   +B_c Z_{l\bmod g}\cos(k_s\cdot x_l).
 \label{eq:signs}
\end{equation}
The modulo operation acts componentwise. The periodic repetition has transform supported at multiples of $h$ in each coordinate, with coefficients
$\widehat Z_t=g^{-d}\sum_i Z_i e^{-2\pi i t\cdot i/g}$. The largest fraction of sites in one cell is at most $2^d/B_0$. At $g=m$ each cell is a single site of the repeated array.
Thus the sidebands are $\pm k_s+ht$ modulo $L$. Each value query can be simulated by a constant number of bit queries, including inverse queries. The lower bound may give the algorithm all geometric factors for free. The letter $s$ here counts steps and has no relation to the sector scale used in Sec.~\ref{sec:upper}.

All occupied input modes have $|k_x|\ge p-1$. An order-$l$ contribution has wave vector equal to a sum of $l$ input vectors, by induction on the quadratic convolution. For $l\le r$, the second component of a sum reaching $k_*$ forces its signed number of sidebands to equal one modulo $h$. This integer has magnitude at most $r$, so it is exactly one. The first component modulo $h=(2r+1)p$ now forces the signed number of shear modes to equal $s$ modulo $2r+1$.

This needs at least $s$ more inputs. Equation~(\ref{eq:gap}) follows. At order $r$ a path uses $s$ positive shear modes and the positive $k_s$ sideband. Shear modes do not interact with one another, so the only nonzero tree shape successively transports the perturbation.

\subsection{Transfer through the decaying shear}
The shear linearization and the decomposition into chains of coupled modes are classical tools~\cite{linxu,vasu}. High-frequency generation of low modes is also familiar in Navier--Stokes analysis~\cite{chai}. We need a signed transfer after a prescribed number of shifts, with a remainder small on the scale of the hidden bias. The base vorticity is $A_c e^{-p^2 t}\cos(px)$ and the base velocity $U=(0,A_c e^{-p^2t}\sin(px)/p,0)$. Denote the full velocity minus $U$ by $w$. The first variation in $w(0)$ preserves transverse wave numbers. In the channel $(k_y,k_z)=(1,0)$ the vertical vorticity closes under this linearized evolution even in three dimensions. Indeed the shear has no $z$ dependence, the horizontal equations in this plane decouple from the vertical velocity, and the curl removes pressure.

Write $\eta_j$ for the vertical vorticity variation at $k_j$. The diagonal rate is $-\lambda_j$ with $\lambda_j=(1-jp)^2+1$. An incoming mode $j$ feeds $j-1$ with coefficient $-(A_c/2)e^{-p^2t}\gamma_j$ and $j+1$ with the opposite sign, where
\begin{equation}
 \gamma_j=p\left(p^{-2}-\lambda_j^{-1}\right).
 \label{eq:gamma}
\end{equation}
This follows by summing the two orders of the vorticity interaction $-(a^\perp\cdot b)/|a|^2$ for $a+b=k$, with $a^\perp=(-a_y,a_x)$. Paths that leave the cube are deleted. The only initial indices reaching zero have $j\equiv s\pmod{2r+1}$, since negative sidebands have opposite first residue modulo $p$. For $j=s$ the coefficient is exactly $(B_c/2)\bar z$ with $\bar z=\widehat Z_0$. Other surviving indices use nonconstant Fourier coefficients of $Z$.

\textbf{Lemma 4 (size of the transfer).}
Write $D_s$ for the response at $k_0$ at time one to unit initial vorticity at $k_s$ in the linearized equation. For fixed $s$ and large $p$, uniformly in the allowed cutoffs,
\begin{equation}
 D_s=(-1)^{s+1}\frac{e^{-2}(A_c/2)^s}{s(s!)^2}
 p^{-(3s+1)}[1+O_s(p^{-1})].
 \label{eq:response}
\end{equation}
The sum of the absolute response coefficients from all other allowed initial sidebands is $O_s(p^{-(3s+3)})$.

\textit{Proof.} The shortest path $s,s-1,\ldots,0$ lies inside the cube and contributes
\begin{align}
 D_s^{(0)}&=e^{-2}(-A_c/2)^s p^{-2s}
       \Big(\prod_{j=1}^s\gamma_j\Big) I_s(p), \nonumber\\
 I_s(p)&=\int_{\substack{x_j\ge0\\\sum_jx_j\le p^2}}
   e^{-\sum_{j=1}^s[j(j+1)-2j/p]x_j}\,d^s x .
 \label{eq:simplex}
\end{align}
Here $x_j/p^2$ is the residence time at $k_j$. Factoring out $e^{-2}$ leaves $\lambda_j-2$ on this segment. The $j$ shear insertions still to come add $jp^2$ to its decay rate. This proves the integral, including its upper time limit. Extending the simplex to the orthant costs an exponentially small tail for fixed $s$. Hence $I_s(p)=[1+O_s(1/p)]/[s!(s+1)!]$. The last transfer is unusually small,
\begin{align}
 \gamma_1&=-2p^{-2}[1+O(1/p)],\nonumber\\
 \gamma_j&=p^{-1}(1-j^{-2})+O_s(p^{-2}),\quad 2\le j\le s .
\end{align}
Using $\prod_{j=2}^s(1-j^{-2})=(s+1)/(2s)$ gives Eq.~(\ref{eq:response}) for the shortest path.

A path with $a$ steps has an ordered integral, before the $\gamma$ and $A_c/2$ factors, bounded by $p^{-2a}/a!$. Drop diffusion and integrate the identical factors $e^{-p^2 t}$ over the ordered simplex. Every allowed starting index has absolute value at least $s$. Any path reaching zero therefore crosses the last $s$ edges from one side. The product on these crossings is $O_s(p^{-(s+1)})$, since on either side the edge at $|j|=1$ has size $O(p^{-2})$. Each other factor is at most $2p$. Counting backwards from zero bounds the total number of paths of length $a$ across all starting indices by $2^a$. Returns from $s$ require $a\ge s+2$, and all other allowed starting indices obey $|j|\ge s+3$. Summing from $a=s+2$ proves the stated remainder uniformly in the grid. \hfill$\square$

\subsection{Controlling the full nonlinear correction}
Draw independent signs with common mean $\mu=\pm 48/\sqrt{B_0}$ for sufficiently large $m$. Only the input distribution changes between the two cases. The mean of $\widehat Z_t$ is zero for nonconstant frequencies and $\mu$ for $t=0$. Its variance is at most $8/B_0$ in both cases. Indeed the modulus of each sign's weight is at most its cell fraction and the sum of these fractions is one. The same argument applies to complex coefficients. Lemma 4 and the triangle inequality in probability $L^2$ show that the root-mean-square contribution of the other sidebands is $O_r(p^{-(3s+3)}/\sqrt{B_0})$. No independence between Fourier coefficients is needed.

It remains to bound repeated interactions of the perturbation with itself. Let $\mathcal R$ be the resulting difference between $J$ and the linearized response. The equation for $w$ consists of the linearization about $U$ and the source $-\Pi_N\nabla\cdot(w\otimes w)$. Here $\Pi_N$ is Galerkin and transverse projection. Taking the physical energy inner product and using incompressibility gives
\begin{equation}
 \sup_{0\le t\le1}\|w(t)\|_2^2
 \le e^{2A_c}\|w(0)\|_2^2 ,
 \label{eq:pert}
\end{equation}
because $\|\nabla U\|_\infty\le A_c$ and the perturbation self-advection drops out. Subscripts $2$ in this section denote physical $L^2$ norms. In the vertical curl of the source at a wave number $k$, two derivatives and convolution Cauchy--Schwarz give a bound $|k|^2\|w(t)\|_2^2$. Propagate this source to $k_0$ using the same linearized equation, now allowing every possible starting index. At length $a$ its wave number has squared length at most $C(1+ap)^2$. The ordered integrals from any insertion time are bounded as in Lemma 4. Thus
\begin{align}
 |\mathcal R|
 &\le C\|w(0)\|_2^2\sum_{a\ge0}
 (1+ap)^2\frac{(2A_c/p)^a}{a!}\nonumber\\
 &\le C'(1+p)^2\|w(0)\|_2^2 .
 \label{eq:rem}
\end{align}
The bound uses the actual perturbation energy, so it includes every higher nonlinear term.

From Eq.~(\ref{eq:input}), each squared initial perturbation coefficient has expectation bounded by $C/(B_0 |k|^2)$. Sum only up to $|k|_\infty\le m$. For the remaining modes use the multiplier bound $1/m^2$ in the squared norm and Parseval on the bounded perturbation samples. This gives
\begin{equation}
 \mathbb E\|w(0)\|_2^2\le\frac{C}{B_0}
 \begin{cases}
  1+\log m,&d=2,\\
  m,&d=3 .
 \end{cases}
 \label{eq:randomenergy}
\end{equation}
For fixed or polylogarithmic $p$ this proves $\mathbb E|\mathcal R|=o(\epsilon_{m,p})$. The slowest case is $d=3$, where the ratio is bounded by a fixed power of $\log m$ times $m^{-1/2}$. The use of velocity energy is important. A bound by the raw vorticity norm would not vanish fast enough.

\subsection{From a signal to a lower bound}
Chebyshev's inequality gives $|\bar z-\mu|\le24/\sqrt{B_0}$ except with probability at most $1/36$. For sufficiently large fixed threshold $p_0(r)$ the factor in brackets in Eq.~(\ref{eq:response}) is at least $0.9$ for $p\ge p_0(r)$. The leading signal $(B_c/2)D_s\bar z$ then has magnitude at least $21.6\epsilon_{m,p}$ on this event. By increasing $p_0(r)$, the other linear sidebands exceed $\epsilon_{m,p}$ with probability at most $1/36$, by their second-moment bound. Equation~(\ref{eq:rem}) and Markov's inequality give the same probability bound for the nonlinear correction for large $m$. Thus, except with probability $1/12$, the sign of $(-1)^{s+1}J$ identifies the bias and $|J|>3\epsilon_{m,p}$. A solver succeeding on every input with probability $2/3$ yields a binary test of success at least $7/12$ under each bias.

For any adaptive classical algorithm, a previously unqueried sign has the same independent bias conditional on its transcript. The relative entropy of the two transcript laws after $q$ queries is $O(q/B_0)$ by the chain rule, including repeated addresses. Pinsker's inequality forces $q=\Omega(B_0)$. This argument permits arbitrary classical computation, randomization and early compression of the data.

For quantum bit queries the acceptance probability is a multilinear polynomial of degree at most twice the query count~\cite{beals}. Averaging over independent signs gives a polynomial of degree $O(q)$ in $\mu$, bounded in $[0,1]$ throughout $[-1,1]$. A constant gap between $\mu=\pm48/\sqrt{B_0}$ requires a derivative $\Omega(\sqrt{B_0})$ in the interior. Bernstein's polynomial inequality bounds the derivative by $O(q)$ there, proving $q=\Omega(\sqrt{B_0})$ as in approximate counting~\cite{nayak}. For fixed $p$, set $a=c_r p^{-(3r-2)}$ and choose $m=\min\{g,\lfloor(a/\epsilon)^{2/d}\rfloor\}$. Rounding $m$ down ensures that the lower-bound tolerance is at least $\epsilon$. We may vary this partition at fixed $g$, since it is used only to construct inputs. Since $g^d=n/h^d$, this gives randomized and quantum lower bounds of orders $\min\{n,\epsilon^{-2}\}$ and $\min\{\sqrt n,\epsilon^{-1}\}$, respectively. Combined with Secs.~\ref{sec:upper} and \ref{sec:classical}, this proves Theorem 1. \hfill$\square$

The reduction has a precise limitation. A classical query for the initial coefficient at $k_s$ would reveal the sign average used in this proof. The low-frequency exclusion makes linear heat evolution and reading the target at time zero ineffective. It does not put a lower bound on the work needed after all Fourier coefficients have been computed.

\subsection{The order can grow with the grid}
\label{sec:growing}
To investigate the ordinary first-block truncation beyond fixed degree, we track the constants in the walk expansion.

\textbf{Corollary 5 (growing first nonzero degree).}
Take $m=g$ odd, $s=r-1\to\infty$, and $p=2\lceil s^2\rceil+1$. Keep Eq.~(\ref{eq:precision}) with the explicit $c_r$ given after Eq.~(\ref{eq:optimal}).
\begin{enumerate}
\item If $s=\lfloor\log\log m/\log\log\log m\rfloor$, the classical and quantum query counts are $\widetilde\Theta(n)$ and $\widetilde\Theta(\sqrt n)$, respectively.
\item If $s=\lfloor c\log m/\log\log m\rfloor$ with fixed $0<c<1/16$, the randomized bound is $\widetilde\Theta(n)$ and both coherent queries and additional gates are at most
\begin{equation}
 n^{1/2+8c/d+o(1)} .
 \label{eq:fastorder}
\end{equation}
There is no matching quantum lower exponent claimed in this second regime.
\end{enumerate}
For both choices, on inputs of probability at least $11/12$ under each bias law, any ordinary first-block truncation of degree below $r$ has error larger than $\epsilon_{m,p}$. In the second regime this gives a necessary degree $\Omega(\log(1/\epsilon)/\log\log(1/\epsilon))$ along the specified family. This degree requirement applies specifically to the ordinary expansion at the origin.

\textit{Proof.} First, the ratio of $I_s(p)$ to the full orthant integral in Eq.~(\ref{eq:simplex}) is at least $1-2/p^2$. To see this, normalize the exponential densities. The sum of their means is at most $2\sum_{j\ge1}1/[j(j+1)]=2$. Apply Markov's inequality. The orthant value differs from $1/[s!(s+1)!]$ by a relative $O(\log(s+1)/p)$ from multiplying the factors $(1-2/[p(j+1)])^{-1}$. For $j\ge2$, the relative error in replacing $\gamma_{\pm j}$ by $(1-j^{-2})/p$ is at most $C/(pj^3)$ by Eq.~(\ref{eq:gamma}). Also $|\gamma_{\pm1}|=2p^{-2}[1+O(1/p)]$. Hence the absolute product on the final $s$ edges on either side is within a constant factor of the positive-side product, and the shortest-path asymptotic has relative error $O(\log(s+1)/p)$.

To avoid losing a factorial on longer paths, keep the heat factors. For a walk of length $s+b$, a residence at index $i$ with $l$ steps remaining contributes the rate
\begin{equation}
 l+(\lambda_i-2)/p^2=l+i^2-2i/p
\end{equation}
in scaled time after removing $e^{-2}$. It is at least one for every preterminal segment. Select in chronological order the first crossings from $j$ to $j-1$, $j=s,\ldots,1$, for a positive starting index, and the reflected crossings for a negative one. Each selected segment has $l\ge j$, so its rate is at least $j(j+1)-2j/p$. Extending the simplex to the orthant now bounds the selected residence factors by the very same orthant product as for the shortest path. All additional residence factors are at most one. Together with the couplings, each extra step therefore costs at most $A_c/p$.

Counting backwards, specify the starting side, positions of the $b$ extra steps and their directions. The remaining $s$ directions are fixed. There are at most $2\binom{s+b}{b}2^b$ paths, including all starting indices, and $\binom{s+b}{b}\le(s+1)^b$. Since $b\ge2$ away from the shortest path, the sum of their absolute responses divided by $|D_s^{(0)}|$ is bounded by
\begin{equation}
 C\sum_{b\ge2}[2A_c(s+1)/p]^b=O(s^2/p^2).
\end{equation}
For a numerical bound put $x=2A_c(s+1)/p$. Keeping the two crossing products separately gives the explicit majorant
\begin{equation}
 \frac{1+\prod_{j=1}^s|\gamma_{-j}/\gamma_j|}{1-2/p^2}
 \frac{x^2}{1-x}
 \label{eq:allpaths}
\end{equation}
for $x<1$. The numerator is bounded independently of $s$ by the product estimates above. The linear sideband and sign tests therefore go through uniformly.

Finally $\log(p^{3s+1}/c_r)=8s\log s+O(s)$ by Stirling's formula. This is $O(\log\log m)$ in the first regime and $(8c+o(1))\log m$ in the second. Since $h=O(s^3)$, $n=m^d\operatorname{polylog}(m)$ for these schedules. In the second regime the ratio of the expected nonlinear remainder to the tolerance is bounded by $m^{-1+8c+o(1)}$ in two dimensions and $m^{-1/2+8c+o(1)}$ in three by Eqs.~(\ref{eq:rem}) and (\ref{eq:randomenergy}). Both tend to zero. The first regime follows with $8c$ replaced by zero. The bias lower bound therefore still holds, and Eq.~(\ref{eq:oracle}) gives the upper bound. The degree claim follows from Eq.~(\ref{eq:gap}) and the output gap on the same events. \hfill$\square$

\subsection{Uniform approximation on a family of phase shifts}
\label{sec:phase}
There is a simple objection to an interpretation of Corollary 5 in terms of general approximation. If the shear is known, its first variation already sums every power of that shear. On the bias distributions, the predictor $D_s^{(0)}\operatorname{Re}\widehat a_{k_s}$ is linear in the data, and its error divided by $\epsilon_{m,p}$ tends to zero in probability along the two growing schedules. Indeed, $\sqrt{B_0}\bar z$ is bounded in probability, the relative return weight tends to zero, and the other sidebands and nonlinear terms obey the bounds just proved.

We now require one predictor for all phases. This gives an exact degree statement even though a direct spectral solution remains inexpensive. In Eq.~(\ref{eq:signs}) replace the two cosines by
\begin{equation}
 \cos(e\cdot x_l+\phi),\qquad \cos(k_s\cdot x_l+\phi)
 \label{eq:orbit}
\end{equation}
with the same unknown $\phi\in[0,2\pi)$. Use either schedule of Corollary 5, with $g=m$, and retain sign arrays satisfying
\begin{align}
 24\le\sqrt{B_0}|\bar z|&\le72,\nonumber\\
 \sqrt{B_0}|\widehat Z_{q e_1}|&\le64|q|
  \quad(0<|q|\le(m-1)/2),\nonumber\\
 \|w(0)\|_{L^2}^2&\le(\log m)^2/m^2 .
 \label{eq:good}
\end{align}
Here $e_1$ is the first coordinate unit vector. The two sideband supports are disjoint modulo $h$, so the last quantity is independent of $\phi$. These are conditions on the input alone. They are promises, with no free phase label or Fourier coefficients.

\textbf{Theorem 6 (exact approximation degree on a promise class).}
Let $\epsilon=\epsilon_{m,p}$. For all sufficiently large $m$, the least total degree of a single real polynomial in the exact sample values that approximates $J$ uniformly to $\epsilon$ on Eqs.~(\ref{eq:orbit})--(\ref{eq:good}) is $r$. Even a real rational approximant with denominator nonzero throughout this class requires numerator degree at least $r$. The optimal randomized and coherent point-query counts on the class are $\Theta(B_0)$ and $\Theta(\sqrt{B_0})$, respectively. This class has a known reference \emph{magnitude} and does not impose the reference phase of Sec.~\ref{sec:copy}.

\textit{Proof.} Under either bias the probability of violating Eq.~(\ref{eq:good}) is at most
\begin{equation}
 8/24^2+(8/64^2)\pi^2/3+o(1)<1/12
\end{equation}
by the variance bounds, a union bound, and Eq.~(\ref{eq:randomenergy}). This also proves existence. The selection rule is unchanged. On this class, uniformly in the signs and phase, we claim
\begin{align}
 J(a)&=J_r(a)+o(\epsilon),\nonumber\\
 J_r(a)&=D_s^{(0)}\operatorname{Re}
 \left[(2\widehat a_e/A_c)^s\widehat a_{k_s}\right]\nonumber\\
 &=D_s^{(0)}(B_c/2)\bar z\cos(r\phi).
 \label{eq:proxy}
\end{align}
Indeed the shortest path uses $s$ positive shear coefficients and one positive sideband. Every linearized path starting at $j$ picks up phase $e^{i(j+1)\phi}$, since the net shear shift is $j$. Absolute walk bounds are unchanged. A starting index $j=s-(2s+3)q$ uses the coefficient $\widehat Z_{qe_1}$, with $q$ taken modulo $m$. At length $s+b$, $|j|\le s+b$ gives $(2s+3)|q|\le2s+b$. For $b\ge2$ this implies that the centered residue of $q$ has magnitude at most $b$. Thus the bound for all longer paths, now including the initial coefficients, is at most
\begin{equation}
 C\,\frac{B_c|D_s^{(0)}|}{\sqrt{B_0}}
 \sum_{b\ge2} b x^b=o(\epsilon)
\end{equation}
with $x$ as in Eq.~(\ref{eq:allpaths}). The nonlinear remainder is $O((1+p)^2(\log m)^2/m^2)=o(\epsilon)$ by the same exponent comparison as in Corollary 5. This proves Eq.~(\ref{eq:proxy}).

Each real sample is linear in $\cos\phi,\sin\phi$ at fixed signs. Every polynomial of degree less than $r$ therefore restricts to a trigonometric polynomial of bandwidth less than $r$. Its alternating average on $\phi_j=j\pi/r$, $0\le j<2r$, vanishes by discrete orthogonality. In contrast, the absolute alternating average of $J$ is at least $(24-o(1))\epsilon$. The signed values alternate with the same margin at every node, since $(B_c/2)|D_s^{(0)}|/\sqrt{B_0}=(1+o(1))\epsilon$. For a real rational approximation with nonvanishing denominator, the denominator has constant sign around this circle. Its numerator would have to alternate as well. This is impossible below degree $r$. The upper bound follows from the explicit polynomial $J_r$.

For the query lower bounds fix $\phi=0$. The bias tests still apply. On the event $|\bar z-\mu|\le24/\sqrt{B_0}$ and the two remaining conditions of Eq.~(\ref{eq:good}), the sign is correct with margin. Its complement has the same probability bound as above. Cap a promise algorithm at its query budget off the promise and use the original, unconditioned bias laws in the entropy and polynomial arguments.

For the upper bounds, estimate the real and imaginary parts of $\widehat a_e$ and $\widehat a_{k_s}$, each a mean of bounded numbers. Normalize the former to unit modulus. Errors $c_0 A_c/s$ and $c_0 B_c/\sqrt{B_0}$, respectively, suffice for a small absolute $c_0$, since the phase power amplifies unit-circle error by at most $s$ and $|\widehat a_{k_s}|\le36B_c/\sqrt{B_0}$. The signed leading term of Eq.~(\ref{eq:response}) can replace $D_s^{(0)}$ with relative error $o(1)$. Ordinary sampling and amplitude estimation then cost $O(s^2+B_0)$ and $O(s+\sqrt{B_0})$, respectively, at constant confidence. \hfill$\square$

The degree obstruction survives a fixed affine change of variables. It concerns real polynomials of the unrounded data. It gives no bound on bit operations, on adaptive choices of expansion center, or on algorithmic depth. Indeed, two initial Fourier coefficients suffice on this restricted class. The general algorithm of Sec.~\ref{sec:upper} has no such input promise.

\section{Copy complexity for amplitude-encoded initial data}
\label{sec:copy}
Copy and reversible-query exponents for normalized linear functionals are studied in Ref.~\cite{vence}. Our task estimates a nonlinear terminal functional of the supplied \emph{initial} state. A coherent value oracle permits repeated use of a preparation circuit and its inverse. The following comparison keeps the same flow and detector and removes those operations. As in Sec.~\ref{sec:hard} take $p$ sufficiently large and fixed. Restrict Eq.~(\ref{eq:gap}) further by specifying a known real shear coefficient
\begin{equation}
 \widehat a_{e}=A_c/2,\qquad e=(p,0,0).
 \label{eq:anchor}
\end{equation}
All lower-bound inputs in Eq.~(\ref{eq:signs}) obey this promise. Indeed no sideband has the shear's first residue modulo $p$. In particular, the query rates of Theorem 1 continue to hold. Condition~(\ref{eq:anchor}) makes the physical scale and sign identifiable from a ray. Both would otherwise require care for a signed output.

\textbf{Proposition 7 (copies of the sampled array).}
Let $\sigma_a^2=n^{-1}\sum_j a_j^2$. If only independent copies of
\begin{equation}
 |\psi_a\rangle=\frac1{\sqrt n\,\sigma_a}\sum_j a_j |j\rangle
\end{equation}
are supplied, the optimal copy count is $\Theta(\epsilon^{-2})$ as $\epsilon\to0$, uniformly on these grids for fixed sufficiently large $p$. This holds with arbitrary joint measurements and even if $\sigma_a$ is supplied. The upper bound needs only single-copy measurements. The encoded object is the scalar input of Eq.~(\ref{eq:input}), which in two dimensions is the mean-free vorticity on the promised class.

\textit{Proof.} Let $c_j=\sqrt{2/n}\cos(e\cdot x_j)$ and $|b\rangle$ be the uniform address state. The overlap $\alpha=\langle c|\psi_a\rangle=A_c/(\sqrt2\,\sigma_a)$ is real and bounded below by $A_c/(\sqrt2 M)$. A projection onto $|c\rangle$ estimates $\alpha^2$ to any small additive error $\delta$ with $O(\delta^{-2})$ copies and constant confidence. Clip the estimate to its allowed range.

On another copy use a uniform control bit. On branch zero apply a unitary with success block $|b\rangle\langle c|$. On branch one apply the identity with success flag. Before measuring the control in the $X$ basis, the joint success component is
\begin{equation}
 (|0\rangle\alpha |b\rangle+|1\rangle|\psi_a\rangle)/\sqrt{2}.
\end{equation}
Record sign $S$ and address $j$ on success, and put $S=0$ on failure. Direct interference gives
\begin{equation}
 \mathbb E[S e^{-ik\cdot x_j}]=\alpha\widehat a_k/\sigma_a .
\end{equation}
This uses one supplied copy without controlling its preparation. The multiplier $\sigma_a/\alpha=A_c/(\sqrt2\,\alpha^2)$ is a Lipschitz function on the clipped interval. Estimate it with an independent batch. The signed records give all required coefficients simultaneously, with bounded variance per coefficient. The weighted sum and projection in Sec.~\ref{sec:classical} give $O(\epsilon^{-2})$ copies by taking $\delta$ proportional to $\epsilon$ and allocating constant failure probabilities.

For the converse take $a^\pm=A_c\cos(e\cdot x)\pm t\cos(k_s\cdot x)$ sampled on the grid of Eq.~(\ref{eq:signs}). The same residue rule holds. Both inputs have squared rms $(A_c^2+t^2)/2$ and the normalized states have overlap $(A_c^2-t^2)/(A_c^2+t^2)$. By Lemma 4 and Eq.~(\ref{eq:rem}),
\begin{equation}
 J(a^+)-J(a^-)=tD_s+O_p(t^2).
\end{equation}
For fixed sufficiently large $p$, $|D_s|$ is bounded below independently of $m,g$. Choose $t$ a sufficiently large constant times $\epsilon$ so that the output intervals are disjoint for small $\epsilon$. For $b$ copies the trace distance is $\sqrt{1-|\langle\psi_+|\psi_-\rangle|^{2b}}=O(\sqrt b\,t)$. Constant bias requires $\Omega(\epsilon^{-2})$ copies. \hfill$\square$

The two lower bounds use different witnesses inside the same task class. A specified input pair already proves the copy lower bound here. Ye, Ma and Chen~\cite{ye} obtain a size-dependent mixture obstruction for different observables, using normalized vortex stretching or filtered flux on a family of three-dimensional velocity states. Their copy problem and the present point-oracle problem have different information resources and different detectors.

\section{Numerical checks and resource interpretation}
\label{sec:checks}
\begin{figure*}[t]
 \includegraphics[width=.98\textwidth]{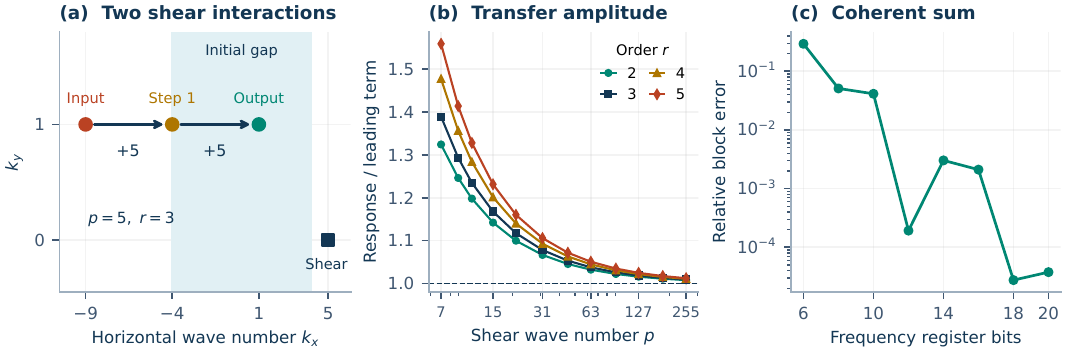}
 \caption{Checks on the mechanism of Theorem 1. (a) The allowed horizontal transfer for $r=3$ and $p=5$. A decaying shear of wave number $5$ moves the input twice along the line $k_y=1$. (b) The linearized response from direct evolution divided by the signed leading term of Eq.~(\ref{eq:response}). The limit is one at each fixed $r$. (c) Relative error of the finite coherent sum for the degree-two block on a $45^2$ grid. The error is oscillatory under refinement. The calculation evaluates matrix elements, without executing a compiled quantum circuit.}
 \label{fig:transfer}
\end{figure*}
All numerical checks were performed on classical computers. We used GPT-6.3 Astra to assist with the derivations, numerical experiments, and formal proofs in Lean.

\emph{Transfer coefficients.} We integrated the coupled linearized Fourier equations both with and without backward steps. The calculation scales each state by the product of its incoming rates to resolve small coefficients. For $p=7$ through $255$ at twelve selected odd values and $r=2,3,4,5$, we compared the one-way transfer with Eq.~(\ref{eq:simplex}) evaluated by the matrix exponential for a sum of independent exponential waiting times. The maximum relative difference was $1.19\times10^{-9}$ after rounding up. This comparison checks the sign, product and residence-time integral. With backward steps included the ratio to the signed asymptote at $p=255$ ranges from $1.0079$ to $1.0123$ after rounding. The heat factor was removed before integration and restored at the observation time. The calculation uses the one-dimensional linearized channel only.

\begin{figure}[tbp]
\includegraphics[width=.96\columnwidth]{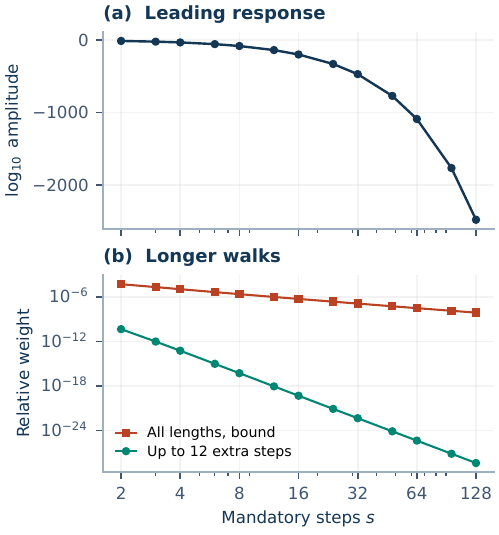}
\caption{Increasing the required degree along $p=2s^2+1$. (a) Absolute value of the leading response in Eq.~(\ref{eq:response}), before multiplication by the input mode. (b) Sum of absolute weights through twelve additional steps with the integration domain extended to the orthant, divided by the shortest orthant weight. The second curve bounds all longer-path weights relative to the actual shortest path. Small relative corrections can coexist with a very small absolute signal.}
\label{fig:order}
\end{figure}
\emph{Growing degree.} We used 90-decimal arithmetic to propagate absolute weights backwards, extending the waiting-time simplex to the orthant. At each step $l$ the factor for a predecessor $i$ is $(A_c/2)|\gamma_i|/[p^2(l+i^2-2i/p)]$. At $s=128$ the sum through twelve extra steps divided by the shortest orthant contribution is about $4.04\times10^{-29}$, below the conservative all-length bound $7.57\times10^{-9}$ in Fig.~\ref{fig:order}. This test evaluates the recurrence for linearized paths and the majorant~(\ref{eq:allpaths}). The proof of Corollary 5 controls the additional nonlinear interactions.

\emph{Full nonlinear flow.} We also integrated the two-dimensional vorticity equation without linearizing it, using fourth-order exponential time differencing~\cite{etd} and zero padding to length greater than $3N$ per axis. The steps were $\Delta t=\min\{c(t+1/(2N^2)),1-t\}$ with $c=0.08,0.04$. Here $g=m$. Ten tests use two sign realizations for each of five grids and carriers. Table~\ref{tab:direct} gives representative results. The signs agree in all ten cases. These small carriers test the transfer mechanism. Appendix~\ref{app:finite} checks finite sufficient conditions for the bias test on a separate, much larger size. We verified the residues of the occupied modes separately on these grids.

\emph{Phase shifts.} We separately applied the angles $j\pi/r$ to three two-dimensional fields with $(r,p,m)=(2,3,3),(3,5,3),(3,3,3)$. All 16 nonlinear runs exhibited the alternating signs of Eq.~(\ref{eq:proxy}). The maximum discrepancy relative to the degree-$r$ value was below $4.61\times10^{-8}$. The maximum relative step change was $6.40\times10^{-7}$ after rounding up. These checks exercise the phase identity at small size, outside the asymptotic promise in Eq.~(\ref{eq:good}). They do not resolve a physical correction smaller than the time discretization error.

\emph{Three dimensions.} For a three-dimensional check we evolved a $45^3$ field with $m=g=p=3$, $r=2$ and the first seed. The independent implementation uses the projected rotational form $\Pi_N[u\times(\nabla\times u)]$. The shortest-path value was $-1.18973489\times10^{-8}$. The finer run returned $-1.18973491\times10^{-8}$, with relative step change $2.17\times10^{-7}$. A nonzero vertical velocity developed from the initial two horizontal components. Its peak sampled $L^2$ norm was $3.04\times10^{-10}$.

\begin{table}[tbp]
\caption{Direct nonlinear calculation at $T=1$ for the first seed. The third column is $(B_c/2)\bar z D_s^{(0)}$. The last column is the relative change on halving the time-step parameter.}
\label{tab:direct}
\begin{ruledtabular}
\begin{tabular}{ccccc}
$(r,p)$&$L$&Shortest path&Full flow&Change\\\hline
$(2,3)$&45&$-5.09886\,10^{-9}$&$-5.09886\,10^{-9}$&$2.2\,10^{-7}$\\
$(2,3)$&75&$-1.28491\,10^{-8}$&$-1.28491\,10^{-8}$&$2.2\,10^{-7}$\\
$(2,3)$&105&$-4.68263\,10^{-9}$&$-4.68263\,10^{-9}$&$2.1\,10^{-7}$\\
$(2,5)$&75&$-5.39883\,10^{-10}$&$-5.39883\,10^{-10}$&$2.7\,10^{-7}$\\
$(3,5)$&105&$2.25532\,10^{-15}$&$2.25532\,10^{-15}$&$6.4\,10^{-7}$\\
\end{tabular}
\end{ruledtabular}
\end{table}

\emph{Access models.} We also checked the Fourier residue rule with unequal cell lengths on five grids in two and three dimensions. For sampling with replacement on a $33^2$ field, the root-mean-square weak initial error divided by $M$ after projection was $0.308$ for $64$ samples and $0.0387$ for $4096$ samples over $64$ repetitions. For an $11^3$ field the corresponding values were $0.329$ and $0.0487$. In nine two-dimensional arrays, direct evaluation of the copy measurement probabilities, including the failure branch, reconstructed all initial Fourier coefficients with maximum absolute discrepancy below $3.2\times10^{-16}$. These are checks of the estimators' algebra and sampling behavior, without quantum hardware.

\emph{Quantum blocks.} Enumerating Eq.~(\ref{eq:merge}) for $(d,N)=(2,4),(2,20),(3,3)$ gives a maximum absolute entrywise difference below $1.4\times10^{-17}$ from the directly scaled matrix. For the Burgers variant, seven even and odd grids from $7$ to $1025$ give errors below $5.6\times10^{-17}$. These checks compare algebraic block entries in floating-point arithmetic. A direct enumeration of the one- and two-leg selection maps on symmetric inputs through eight legs agrees with Eq.~(\ref{eq:mark}) to less than $10^{-14}$ in vector norm. For the first case of Table~\ref{tab:direct}, we computed the degree-two matrix element of Eq.~(\ref{eq:split}) on $2^{20}$ Cauchy midpoints, setting the success block to zero beyond $|\xi|=2^{20/3}$. The projected sum gives $-5.09906\times10^{-9}$ versus $-5.09886\times10^{-9}$ from the exact degree-two convolution. The relative error is $3.78\times10^{-5}$. This quadrature experiment uses a heuristic cutoff for illustration. The uniform accuracy argument in Sec.~\ref{sec:upper} uses a more conservative choice.

\emph{Finite-precision resource estimates.} Here $W_2\simeq7.51\times10^{-3}$. Even if only the degree-two term were needed, a ten-percent relative target on a $5.1\times10^{-9}$ signal gives $W_2/\epsilon\simeq1.5\times10^7$ before confidence and synthesis costs. The example contains only $2025$ sites. The query separation does not predict a crossover on these sizes. The quadrature addresses are held in superposition, but the amplitude estimation calls are sequential. These are distinct costs.

\section{Discussion}
Every input is a single trajectory. On the lower-bound family, removing advection makes the output vanish. Coherent mean estimation supplies the speedup exponent. Theorem 6 separates these roles sharply. The uniform polynomial degree grows, yet a two-coefficient formula attains the optimal query count on the phase family. Even on the full small-data ball, a tree expansion with unrestricted preprocessing gives the same query upper bound (\hyperref[sup:app:trees]{Supplemental Notes, Appendix D}). Section~\ref{sec:upper} achieves it with near-matching additional gate cost and polylogarithmic space.

The scalar comparison diverges on the hard instances in every admissible linear metric (Appendix~\ref{app:row}), while the weighted interaction admits a bounded circuit scale. At fixed accuracy, Lemma 3 permits a coarse grid. Appendix~\ref{app:coarse} gives another classical baseline with spectral input. Thus a growing grid alone does not create a query advantage. The three-dimensional comparison concerns a single input polarization.

The lower bound includes direct statistical, tensor and reduced-order methods with point inputs. Whether propagation itself can be accelerated when both computers already have cheap spectral data remains open. Continuum error at shrinking tolerances, strong inertial transfer and conserved lattice moments without coercive one-step damping require separate analysis.

\section*{Data Availability}
The numerical results and simulation parameters are reported in Sec.~\ref{sec:checks} and the \hyperref[sup:start]{Supplemental Notes}. The simulation code is not distributed with the article.

\section*{AI Use Disclosure}
Under the authors' close supervision and guidance, GPT-6.3 Astra assisted with the literature review, theoretical derivations, numerical experiments, formal verification in Lean, and manuscript drafting. Mathematical results essential to the paper's main arguments were formally verified in Lean. The authors have reviewed the manuscript and take full responsibility for its content.

\begingroup
\appendix

\section{Encoding the weighted Fourier interaction}
\label{app:row}
We give a direct construction using a projection on either input address. This avoids singular-value amplification. For $k=a+b$ with all three modes retained, write the weighted ordered-pair block in the $\dot H^1$ coordinates as
\begin{align}
 \widetilde B_{k;a,b}&=w_{ab}T_{ab},\nonumber\\
 w_{ab}&=\frac{\sqrt{2}|k|}{|a||b|\sqrt{|a|^2+|b|^2}} .
\end{align}
The angular map $T_{ab}$ averages the two orders of contraction against $k/|k|$, including the phase $-i$ and the transverse projections before and after contraction. Each order is a contraction on the full tensor product. A transverse projection is the average of the identity and the reflection across the transverse plane. A change of basis and a projection implement contraction with a unit vector. All polarization spaces have constant dimension.

\emph{Address weights.} Start at $m_1=1$ and set $m_{i+1}=\lfloor17m_i/16\rfloor+1$. Put $\rho_a=m_i^{-2}$ for $m_i\le|a|_\infty<m_{i+1}$, truncating the last shell at $N$. Then
\begin{align}
 Z&=\sum_a\rho_a^2\le (17/16)^4\,26\zeta(2)<64,\nonumber\\
 w_{ab}&\le2/(|a||b|)\le \rho_a+\rho_b .
 \label{eq:rho}
\end{align}
The first inequality uses the count in Eq.~(\ref{eq:14}). Prepare the address state $\sum_a \rho_a|a\rangle/\sqrt Z$ by first preparing a shell with amplitude proportional to $\sqrt{\#\mathrm{shell}}\,m_i^{-2}$. In each shell choose the first coordinate outside the inner cube, weighted by the corresponding number of points. Each resulting region is a union of two boxes sampled by uniform integer preparation. The address determines the shell and the box, so erase the labels reversibly.

\emph{Merge.} First apply the local success block $T_{ab}w_{ab}/(\rho_a+\rho_b)$ with the addresses retained. Mark invalid sums as failures. In one branch reversibly relabel $(a,b)$ as $(k,a)$ and apply the inverse address preparation to the second label. A zero label gives the factor $\rho_a/\sqrt Z$. In the other branch retain $b$ instead. Preparing and unpreparing an equal superposition of the two choices gives
\begin{equation}
 \frac{w_{ab}T_{ab}}{\rho_a+\rho_b}
 \frac{\rho_a+\rho_b}{2\sqrt Z}
 =\frac{\widetilde B_{k;a,b}}{2\sqrt Z}.
 \label{eq:merge}
\end{equation}
All auxiliary labels on the success branch have been erased. This is a rectangular block, with a common padding convention in both branches. A final rotation of amplitude $2\sqrt Z/16$ gives scale $\beta=16$. In particular no row or column multiplicity is assumed to be one after polarization is included.

There are $O(\log(2N))$ shells. Shell counts are differences of powers of integers of $O(\log N)$ bits. The nonzero local denominators have polynomial inverse bounds in $N$. Controlled arithmetic, reflections and rotations to operator error $\eta$ cost $\operatorname{polylog}(N/\eta)$ gates. For a scalar success amplitude use absolute error $O(\eta^2)$ before taking its complement, clipping to the allowed interval. The local operations are controlled direct sums, so their errors are bounded by the largest branch error. Allocate errors over the elementary operations by telescoping. The construction uses no initial-data queries.

\subsection{Simultaneous normalization for a centered Burgers stencil}
\label{app:burgers}
Theorem 41 of Ref.~\cite{contour} gives grid-uniform normalization at fixed degree for a weighted contour schedule. We show precisely what changes on its periodic example. This is an application of our construction to a different equation. No fluid query lower bound is transferred here.

Use the conservative centered stencil of Ref.~\cite{contour}, Eq.~(4), with $h_B=2\pi/n$ and Fourier coefficients defined by the sample average. Let the conserved mean $U$ be known and expand in the fluctuation about $U$, with pointwise initial bound $M_B$. Assume queries for the centered values scaled by $M_B$. Their normalized Fourier transform after a signed rotation prepares the fluctuation column with scale $M_B$ by Parseval, as in Sec.~\ref{sec:upper}. Exclude the zero mode, put
\begin{equation}
 \omega_k=4h_B^{-2}\sin^2(\pi k/n),\quad
 d_k=h_B^{-1}\sin(2\pi k/n),
\end{equation}
and use signed frequencies. The linear multiplier is $-\nu\omega_k-iU d_k$. The quadratic coefficient is $-i d_k/2$ for $a+b=k$ modulo $n$. Here $\omega_k\ge c_\omega |k|^2$ with $c_\omega=4/\pi^2$ and $|d_k|\le\sqrt{\omega_k}$. With the same shells and $\rho_a=m_i^{-1}$ we have $Z\le(17/16)^2\,2\zeta(2)<4$. The quadratic mean dominates the harmonic mean, giving
\begin{align}
 |\widetilde B_{k;a,b}|
 &\le \frac{1}{2\nu\sqrt{c_\omega}}
      \sqrt{\frac{2}{a^2+b^2}}
 \le \frac{\rho_a+\rho_b}{4\nu\sqrt{c_\omega}} .
\end{align}
Use the local scalar $4\nu\sqrt{c_\omega}\widetilde B_{k;a,b}/(\rho_a+\rho_b)$, combine the two addresses by modular addition as in Eq.~(\ref{eq:merge}), then attenuate by $\sqrt Z/2$. This gives scale $\beta_B=1/(\nu\sqrt{c_\omega})=\pi/(2\nu)$. When $n$ is even count the Nyquist label once. The zero output coefficient vanishes identically.

To include the known mean, sum $U d_k$ over the tensor legs into a diagonal $H$, with $|H|\le\chi\mathcal D$ and $\chi=|U|/(\nu\sqrt{c_\omega})$. For the full generator $G$, redefine
\begin{equation}
 E=\mathcal D^{-1/2}(G+\mathcal D+iH)\mathcal D^{-1/2}.
\end{equation}
This removes the entire diagonal, preserving strict upper triangularity. Replace $zI+T\mathcal D$ by $zI+T\mathcal D+iTH$ in both diagonal denominators in Sec.~\ref{sec:upper}. The real part bounds $\|F\|\le1$. The triangle inequality gives $\|J_\xi\|\le\sqrt{1+\chi}$, since the denominator modulus dominates $T\mathcal D$ entrywise. The same principal-root factorization applies. The four $J_\xi$ factors in each split cost $(1+\chi)^2$ in total. On any fixed time interval the derivative and quadrature estimates change only by fixed factors.

Consequently, if $\theta_B=M_B\beta_B<1$, the sum of first-block scales is at most
\begin{equation}
 \frac{e M_B(1+\chi)^2}{2(1-\theta_B)^2}
\end{equation}
for every grid and every truncation degree. Theorem 2 applies by choosing a sector scale strictly between $M_B$ and $1/\beta_B$. For the example in Sec.~9.2 of Ref.~\cite{contour}, $\nu=1/2$, $U=0.3$ and the fluctuation $0.2\cos x+0.1\sin 2x$ permits $M_B=0.3$, hence $\theta_B=0.3\pi<1$. The expansion center, integration rule and sector weights differ from those used for Eq.~(40) of that work. This result bounds the normalization for the fluctuation. It gives no uniform lower bound on the probability of preparing a normalized final state.

\subsection{Check on the metric obstruction for the hard family}
\label{app:metric}
Here and in Appendix~\ref{app:fixed}, $P$ denotes a positive definite metric, distinct from the integer $p$ and the Leray projectors. In physical velocity variables let $B_N$ be the symmetric representative of the quadratic term, $J_N=B_N(u_0\otimes\cdot)$, and $d_N=(d-1)(L^d-1)$. For any admissible $P$,
\begin{equation}
 R_{P,N}\ge\rho(J_N)\ge
 \sqrt{|\operatorname{tr}(J_N^2)|/d_N},
 \label{eq:trhard}
\end{equation}
since $-\mu_P(\Delta)\le1$ and the induced norm of $J_N$ is bounded by the numerator of Eq.~(\ref{eq:RP}). Write $-2J_N=C+S$ with $Cw=\Pi_N(u_0\cdot\nabla w)$ and $Sw=\Pi_N(w\cdot\nabla u_0)$. Then $C$ is skew adjoint and $\|S\|_F\le\sqrt{d_N}M$ by Parseval. For the family of Eq.~(\ref{eq:signs}) the coefficient of the shear at $e$ has magnitude $A_c/(2p)$ and cannot be canceled by sidebands. For $N\gg p$, restrict the input wave number $q$ to $N/4\le q_y\le N/2$, $|q|_\infty\le N/2$. There are $\Omega(d_N)$ of these vectors and $\operatorname{tr}(P_qP_{q+e})$ is bounded below by a positive constant. Their contributions from this one shift give $\|C\|_F\ge c\sqrt{d_N}A_c N/p$ by Eq.~(\ref{eq:frob}). Thus $\|S\|_F/\|C\|_F=o(1)$, and the trace of $C^2$ dominates the remaining terms. It follows that $\inf_P R_{P,N}=\Omega(N/p)$ even for these grid-dependent inputs. The metric-independent trace detects rapid transport that the weighted bound can absorb.

\section{Cutoff criterion for the two-leg tensor norm}\label{app:cutoff}
Consider mean-zero incompressible Navier--Stokes on a $2\pi$-periodic box in $d=2,3$. Use the Fourier series convention $u(x)=\sum_k u_k e^{ik\cdot x}$ and retain $0<|k|_\infty\le N$. Let $P_k=I-kk^\top/|k|^2$ be the Leray projector. The retained transverse velocities satisfy
\begin{equation}
 \dot u_k=-\nu|k|^2u_k-iP_k\sum_{p+q=k}(k\cdot u_p)u_q+f_k .
\end{equation}
We use exact Galerkin convolution without aliasing. Write $v_k=|k|^\sigma u_k$ with $\sigma\ge0$ and $|\cdot|$ the Euclidean norm. The physical state norm in these coordinates is the homogeneous Sobolev norm. Here $D_k^{\rm mode}=\nu|k|^2 I$ and $\delta=\nu$. Let $b_N$ be Eq.~(\ref{eq:direction}) for the symmetrized advective nonlinearity in these coordinates.

\textbf{Proposition A (cutoff criterion for the coupling norm).}
At fixed $\nu>0$, $\sup_N b_N<\infty$ holds precisely for
\begin{equation}
 d=2:\ \sigma>0,\qquad d=3:\ \sigma\ge 1/2.
\end{equation}
At $d=3$, $\sigma=1/2$ one may use $b_N\le32/\nu$ uniformly. This threshold concerns the operator on a two-leg Hilbert tensor space. It makes no necessity claim for the physical dynamics on product vectors.

\textit{Proof.} The ordered input pair $(p,q)$ feeds only $k=p+q$. Up to a phase, the symmetrized output on polarizations $a\perp p$ and $c\perp q$ is
\begin{equation}
 \frac{|k|^\sigma}{|p|^\sigma|q|^\sigma}
 P_k\frac{(k\cdot a)c+(k\cdot c)a}{2}.
\end{equation}
Contraction with a unit vector on one leg has operator norm one before transverse projection. Thus the symmetrized angular map, after removing $|k|$, has operator norm at most one. Orthogonality of input sets for distinct outputs and Cauchy--Schwarz give
\begin{align}
 \nu^2 b_N^2&\le 2\sup_{k\ne0} S_\sigma(k),\\
 S_\sigma(k)&=\sum_{p+q=k}
 \frac{|k|^{2\sigma}}{|p|^{2\sigma}|q|^{2\sigma}(|p|^2+|q|^2)}.
 \label{eq:lattice}
\end{align}
The zero modes are excluded and extending the sum to the infinite lattice only enlarges it. By symmetry restrict to $|p|\le|q|$ and double. Since $|k|\le2|q|$, the sum is at most $2^{2\sigma}\sum_{p\ne0}|p|^{-2\sigma-2}$, finite for $2\sigma+2>d$.

For $d=3,\sigma=1/2$, let $r=|k|\ge1$. In the restricted sum with $|p|\le r$ we have $|q|\ge r/2$, so each term is at most $8/(r^2|p|)$. There are $24j^2+2\le26j^2$ sites at $|p|_\infty=j$. This part is bounded by 208. For $|p|>r$ each term is at most $r/(2|p|^4)$ and $|p|_\infty>r/\sqrt3$. Using $\sum_{j>x}j^{-2}\le2/x$ for $x>0$ gives a bound of $26\sqrt3$. Including both orderings and the factor two in Eq.~(\ref{eq:lattice}) yields $\nu b_N\le2\sqrt{208+26\sqrt3}<32$.

For necessity a single transverse output row suffices. Choose $k$ along $e_1$ and read out $e_2$. In three dimensions take $k=n e_1$ with $n=\lfloor N/2\rfloor$ and $p/n$ in a sufficiently small fixed box about $(1,1,0)$. Then $q/n$ is near $(0,-1,0)$. At the box center choose the unit polarizations $a=(-1,1,0)/\sqrt2$ and $c=(1,0,0)$. The angular factor in the row has absolute value $1/(2\sqrt2)$ and stays bounded below in a small box by continuous projection and normalization. There are $\Omega(n^3)$ ordered pairs, each with scalar weight of order $n^{-\sigma-1}/\nu$. Their squared contributions add in the row norm, so $b_N=\Omega(n^{1/2-\sigma}/\nu)$.

For $d=3$, keeping the cutoff in the upper sum above gives the matching $O(N^{1/2-\sigma}/\nu)$ bound when $0\le\sigma<1/2$.

In two dimensions with $\sigma=0$ the transverse space is one dimensional at each wave number. Thus $\nu^2 b_N^2$ is the maximum of the squared row norms with viscosity removed. Put $e=k/|k|$, $a_p=p^\perp/|p|$ and $q=k-p$. A pair contributes
\begin{equation}
 \frac{|(e\cdot a_p)(e^\perp\cdot a_q)
 +(e\cdot a_q)(e^\perp\cdot a_p)|^2}
 {2(|p|^2+|q|^2)}.
\end{equation}
The region $|p|\le 2|k|$ contributes $O(1)$ uniformly, since the denominator is at least $|k|^2$. Outside this region $a_q=-a_p+O(|k|/|p|)$ and the summand is
\begin{equation}
 \frac{\cos^2\vartheta\sin^2\vartheta}{|p|^2}
 +O(|k|/|p|^3),\qquad \vartheta=\angle(p,k).
\end{equation}
The error sums to $O(1)$ uniformly. The leading function has gradient $O(|p|^{-3})$. Replacing its lattice sum over a circular annulus by the integral over unit cells changes it by $O(1)$, including the boundary cells. For the upper bound enlarge to $2|k|<|p|\le\sqrt2 N$, taking the sum as zero if empty. For the lower bound use $k=e_1$ and $2<|p|\le N-1$. The angular integral is $\pi/4$, proving
\begin{equation}
 \nu^2 b_N^2=(\pi/4)\log N+O(1).
 \label{eq:endpoint}
\end{equation}
The row functional is symmetric under exchange of the two legs, so restricting to the symmetric subspace leaves its norm unchanged. Complex Fourier coordinates are the complexification of the real field space with the conjugacy constraint. The induced norms agree. \hfill$\square$

As a check, the squared row norm at $k=e_1$ for unit viscosity increases from $6.11672$ at $N=2048$ to $6.66107$ at $N=4096$. Dividing the unrounded increment by $\log 2$ gives $0.78533$, close to $\pi/4$. This tests one row, with the supremum controlled analytically.

\textbf{Corollary.} In three dimensions let $m_0=\norm{u_0}_{\dot H^{1/2}}$ and $F=\norm{f}_{\dot H^{-1/2}}$, with a time-independent solenoidal force. If there are $m_0\le M<s$ such that
\begin{equation}
 32r/\nu + F/(\nu r)<1\qquad (r=M,s),
\end{equation}
Theorem 2 gives the same order bound at every cutoff, using $32/\nu$ and $F/\nu$ in place of $b$ and $g$. Indeed spectral projections decrease both norms. In the unforced case $32m_0<\nu$ suffices. The constant is intentionally conservative. The statement compares each finite section with its corresponding Galerkin dynamics. It does not bound spatial discretization error. The linear operator scale still grows as $\nu N^2$ and the physical size of a high-Reynolds-number input can violate the test by a large factor. 
\subsection{Comparison with parabolic tensor estimates}
The relation to the tensor condition of Heinzelreiter and Pearson~\cite{hp} can be seen without a truncation. In the periodic homogeneous scale generated by $-\Delta$, the squared two-leg energy norm with \emph{summed} input dissipations is
\begin{equation}
 \sum_{p,q}|p|^{2\sigma}|q|^{2\sigma}
 (|p|^2+|q|^2)\norm{X_{p,q}}^2 .
 \label{eq:hp}
\end{equation}
The output has squared weight $|k|^{2\sigma-2}$. The best constant for this version of their (A4) with $\alpha=\sigma$ and $\varepsilon=0$ is exactly $\nu b_N/\sqrt 2$ for our Galerkin coupling. The $\sqrt{2}$ is due to averaging the two input rates. This equality follows by the substitution $v_k=|k|^\sigma u_k$. In particular, the weighting principle itself is already present in the parabolic theory.

There are two qualifications. First, Lemma 5 of Ref.~\cite{hp} already controls degree dependence in its energy spaces. Their Proposition 4 allows time-dependent forcing under the stated assumptions. Their Theorem 2 bounds the first sector in $L^\infty(0,T;V^\alpha)$ and explicitly allows $T=\infty$ for $\lambda=0$ when the trajectory has the required space-time regularity. Its bound uses the norm of that trajectory. Here an invariant ball and an exponentially weighted energy integral give a bound directly in finite-dimensional input data. A persistent constant force enters at index $\sigma-1$. A nonzero steady state can have infinite unweighted time-integrated energy.

Second, the strict range $\sigma>d/2-1$ is closely related to the moment estimates of Ref.~\cite{fur2} and the discussion in Sec.~5.2.2 of Ref.~\cite{hp}. Our endpoint and converse statements specify the tensor completion. In particular, at $d=2,\sigma=0$ an estimate on individual products cannot by itself provide a uniform bound on the full Hilbert tensor space in Eq.~(\ref{eq:hp}). For a finite illustration, the functional $X\mapsto\operatorname{tr}X$ has norm one on unit decomposable tensors but norm $\sqrt n$ on the Hilbert tensor square of $\mathbb R^n$. For the present convolution the accumulating row in the proof of Proposition A gives a direct obstruction. The bounded-domain setting and choice of elliptic operator in Ref.~\cite{hp} differ from our periodic homogeneous setting. Equation~(\ref{eq:endpoint}) concerns the specified periodic completion. Estimates in other tensor norms and estimates along physical trajectories require separate comparisons.

\section{Fixed inputs under refinement}\label{app:fixed}
We now compare with Eq.~(\ref{eq:RP}) in the physical velocity variables. Sobolev rescalings are included in its infimum. Let $\Pi_N$ project onto the retained transverse modes and set
$m_N=(d-1)[(2N+1)^d-1]$. Write $\norm{\cdot}_2$ for the $L^2$ norm with normalized volume measure.

\textbf{Proposition B (scalar metric obstruction).}
For $d=2,3$ fix any nonzero real, mean-zero, divergence-free $u_*\in L^2$ and set $u_N=\Pi_Nu_*$. With $A_N=\nu\Delta$, $f=0$, and $B_N$ the symmetric quadratic map in the physical coordinates,
\begin{equation}
 \liminf_{N\to\infty}\frac1N
 \inf_{P\succ0:\,\mu_P(A_N)<0} R_{P,N}
 \ \ge\ \frac{\norm{u_*}_2}{2\sqrt3\,\nu}.
 \label{eq:lower}
\end{equation}
Only the input is projected. The statement requires no regularity of its subsequent continuum evolution.

\textit{Proof.} Contract one input of $B_N$ against $u_N$, giving $J_N=B_N(u_N\otimes\cdot)$. Its norm in any admissible metric dominates its spectral radius. Also $\mu_P(A_N)\ge-\nu$ by the eigenvalue on a unit wave number. Hence
\begin{equation}
 \nu R_{P,N}\ge \rho(J_N)\ge
 \sqrt{|\operatorname{tr}J_N^2|/m_N}.
 \label{eq:trace}
\end{equation}
Here we used $\norm{u_N\otimes w}_{P\otimes P}=\norm{u_N}_P\norm w_P$. This bound also applies to any invertible linear change of variables with the corresponding Hilbert product norm.

In the original Fourier metric write $-2J_N=C_N+S_N$, where
\begin{align}
 C_N w&=\Pi_N[(u_N\cdot\nabla)w],\nonumber\\
 S_N w&=\Pi_N[(w\cdot\nabla)u_N].
\end{align}
Reality and incompressibility give $C_N^\dagger=-C_N$ by integration by parts. The Frobenius norm of $S_N$ obeys
\begin{equation}
 \norm{S_N}_F^2\le m_N\sum_{p\ {\rm retained}}
 |p|^2|\widehat u_{*,p}|^2=o(m_N N^2).
\end{equation}
Indeed each transverse input basis vector gives at most the indicated sum of squared amplitudes. After division by $N^2$ the summands tend to zero and are bounded by $d|\widehat u_{*,p}|^2$.

For the transport term, summing the squared entries over both polarizations gives
\begin{equation}
 \norm{C_N}_F^2=\sum_{p,q}
 |q\cdot\widehat u_{*,p}|^2
 \operatorname{tr}(P_qP_{q+p}),
 \label{eq:frob}
\end{equation}
where $p,q,q+p$ must all be retained. For fixed $p$, the shift loses $O_p(N^{d-1})$ boundary sites. The trace approaches $d-1$ as $|q|\to\infty$ since the two transverse planes approach one another. For the full cube the average of $q_i q_j/N^2$ approaches $\delta_{ij}/3$ by reflection and summation of squares. Thus the contribution of a fixed $p$ to Eq.~(\ref{eq:frob}) divided by $m_N N^2$ tends to $|\widehat u_{*,p}|^2/3$. It is bounded by $d|\widehat u_{*,p}|^2$, so summation commutes with this limit. Finally, $\operatorname{tr} C_N^2=-\norm{C_N}_F^2$. Frobenius Cauchy--Schwarz bounds all terms containing $S_N$ by $o(m_NN^2)$. Consequently
\begin{equation}
 \frac{\operatorname{tr}J_N^2}{m_N N^2}
 \longrightarrow -\frac{\norm{u_*}_2^2}{12}.
\end{equation}
Equation~(\ref{eq:trace}) proves the result. \hfill$\square$

The growth comes from transport of a rapidly oscillating perturbation by the fixed initial velocity. Its skew-adjoint part is invisible in a real energy balance on the diagonal. The trace of the squared operator still detects it in the scalar comparison. A change of linear metric cannot alter this trace. For any bilinear representative $B'$ of the same quadratic field, polarization gives $B_N=B'\Pi_{\rm sym}$ with $\Pi_{\rm sym}$ orthogonal for every $P\otimes P$. The lower bound therefore holds for all such representatives. For a fixed nonzero $u_*\in\dot H^\sigma$ with $\sigma>d/2$, it has optimal order. Take the metric $P_\sigma$ of that space. Splitting the pair sum at $|p|=|q|$ and using $|k|\le\sqrt d N$ gives
\begin{equation}
 \|B_N\|_{P_\sigma\otimes P_\sigma\to P_\sigma}^2
 \le 2^{2\sigma+1}dN^2\sum_{p\ne0}|p|^{-2\sigma}.
\end{equation}
Since $-\mu_{P_\sigma}(A_N)=\nu$, the infimum in Eq.~(\ref{eq:lower}) before division by $N$ is $\Theta(N)$. This comparison uses the specified Hilbert tensor norm. It does not cover shifted equilibria, changes of variables that depend on the state, or estimates exploiting cancellations on factorized inputs.

\begin{figure*}[t]
\includegraphics[width=.95\textwidth]{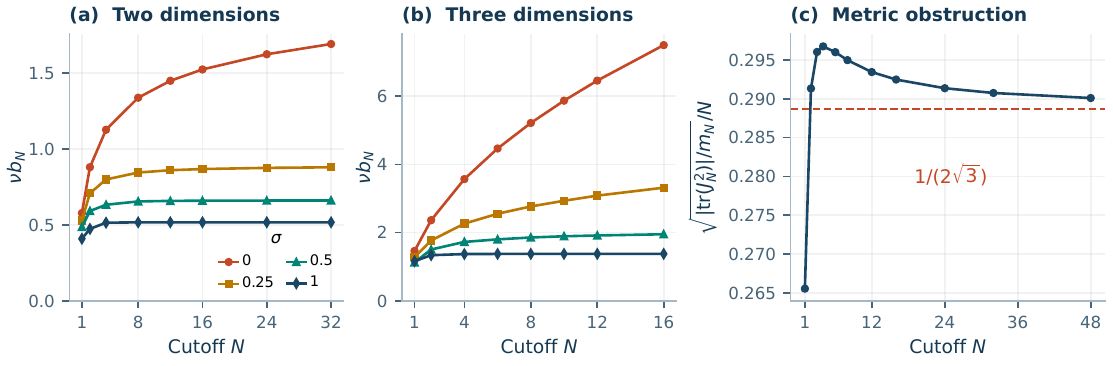}
\caption{Two different operators under refinement at $\nu=1$. (a),(b) Spectral norms of the symmetric weighted quadratic map computed from all output blocks, using exact lattice symmetries to reduce enumeration. Curves are guides to the eye. (c) The invariant lower bound in Eq.~(\ref{eq:trace}) divided by $N$ for the cyclic datum of Eq.~(\ref{eq:cyclic}) rescaled to unit norm. The dashed line is the analytical limit of this lower bound. It need not be the limit of the optimized scalar test.}
\label{fig:cutoff}
\end{figure*}

\subsection{Truncation orders for a fixed flow}
Consider $\nu=1$, $d=3$, $f=0$, and
\begin{equation}
 u_*=a(\cos y,\cos z,\cos x),\qquad
 a=0.01\sqrt{2/3}.
 \label{eq:cyclic}
\end{equation}
Both $\norm{u_*}_2$ and $\norm{u_*}_{\dot H^{1/2}}$ equal $m=0.01$. An explicit finite-cutoff version of the obstruction follows by retaining only the cube $|q|_\infty\le N-1$ in Eq.~(\ref{eq:frob}). The two projectors in three dimensions have trace of their product at least one, and each active $p$ has unit length. Terms with $q=0$ or $q+p=0$ vanish by transversality. Summing the second moments gives
\begin{align}
 A_N'&=\frac{(2N-1)^3}{(2N+1)^3-1}\frac{N(N-1)}{6},\nonumber\\
 \frac{\norm{C_N}_F}{\sqrt{m_N}}&\ge m\sqrt{A_N'},\qquad
 \frac{\norm{S_N}_F}{\sqrt{m_N}}\le m .
\end{align}
For $N\ge512$, $\sqrt{A_N'}>1$. The function $x^2-2x-1$ increases there, and the trace estimate gives
\begin{equation}
 R_{P,N}\ge\frac{m}{2}\sqrt{A_N'-2\sqrt{A_N'}-1}>1.036 .
\end{equation}
Both positive factors in $A_N'$ increase with $N$. The threshold $512$ is sufficient and need not be minimal.

With the weighted test, $M=0.01$ and $s=0.025$ give $q(M)\le0.32$ and $q(s)\le0.8$ at every cutoff by Proposition A. Equation~(\ref{eq:bound}) certifies an all-time $\dot H^{1/2}$ field error below $10^{-8}$ at $K=16$. For the single observable $\operatorname{Im}\widehat u_x(0,1,1)$ at $T=1/2$, Appendix~\ref{app:mode} proves that the smallest order at this tolerance is exactly two. Order 16 is a sufficient choice, with bound $9.32\times10^{-9}$ after rounding up. Choosing $s=0.027$ instead also certifies order 15. Thus failure of the scalar test, a sufficient order for the field and the minimum order for an observable can all be quantified on the very same data.

We computed the block norms from the largest eigenvalues of the output Gram matrices. For example at $d=3,N=16$, $\nu b_N$ is $7.497,3.316,1.950,1.375$ at $\sigma=0,1/4,1/2,1$, respectively. The bound $32$ at the endpoint is deliberately conservative. For the unit version of Eq.~(\ref{eq:cyclic}), the ratio in Fig.~\ref{fig:cutoff}(c) is $0.2901$ at $N=48$, compared with the limit $0.2887$.

\section{Minimum order of a generated Fourier mode}\label{app:mode}
For the cyclic field of Eq.~(\ref{eq:cyclic}) at $\nu=1$, $T=1/2$, we show that the smallest ordinary first-block degree attaining absolute error $10^{-8}$ for $J=\operatorname{Im}\widehat u_x(0,1,1)$ is two for every $N\ge1$.

Use the Fourier sum norm $\|u\|_W=\sum_k\|u_k\|_2$. The norm of the bilinear Duhamel map on trajectories over this interval is bounded by
\begin{equation}
 L_T\le\int_0^{1/2}\sup_{r>0} r e^{-r^2t}\,dt=e^{-1/2}.
\end{equation}
This follows by convolution and the contraction of the Leray projection. Write $w=3a$ and use $L=e^{-1/2}$. The degree-$n$ homogeneous coefficient has trajectory norm at most $\mathcal C_{n-1}L^{n-1}w^n$ by induction on the binary convolution, with $\mathcal C_m$ the Catalan numbers. Hence the tail starting at degree $n$ is at most
\begin{equation}
 R_n=\mathcal C_{n-1}L^{n-1}w^n/(1-4Lw).
\end{equation}
A shift by $(\pi,\pi,\pi)$ changes the sign of the initial field but preserves the target mode. Odd degrees vanish there. The second-degree term is $J_2=-a^2 T e^{-2T}/4=-3.065662\ldots\times10^{-6}$. Even $R_4<4.28\times10^{-7}$ proves that the first-order prediction zero fails. Since $R_6<7.92\times10^{-10}$, order four suffices.

To sharpen the conclusion, define the ordered convolution without its phase as
\begin{equation}
 [X*Y]_k=\sum_{p+q=k}(k\cdot X_p)P_k Y_q .
\end{equation}
All sums respect the cutoff. Use $U=2\widehat u_0/a$, $V=U*U$, $Z=U*V+V*U$ and let $Z_m$ be $Z$ restricted to squared wave number $m$. For the $x$ component at $(0,1,1)$, $V$ gives one, $V*V$ gives zero, and $U*Z_m+Z_m*U$ gives $4$ at $m=1$, $\mathbf 1_{N\ge2}$ at $m=5$, and zero otherwise. These finite identities follow by substitution of the six signed coordinate wave numbers. The supplied rational enumeration checks $N=1,2,3,4$ exactly, covering all larger cutoffs since degree four cannot access higher wave numbers. All nonzero entries of $V$ have squared wave number two. With $h_m(t)=\int_0^t e^{-m(t-v)}v e^{-3v}\,dv\le t^2/2$, the fourth contribution is
\begin{align}
 J_4^{\rm term}&=(a/2)^4\int_0^T e^{-2(T-t)-t}\nonumber\\
 &\ \times[4h_1(t)+\mathbf 1_{N\ge2}h_5(t)]\,dt .
\end{align}
It is bounded by $5(a/2)^4/48<3\times10^{-11}$. Adding $R_6$ proves an error below $8.22\times10^{-10}$ already at order two. This is a weak-data, finite-time result. The same sparse convolution permits a constant-size classical evaluation of this mode under the promise, removing any inference of quantum speedup.

\section{Resolution needed by a classical Fourier calculation}
\label{app:coarse}
Assume classical Fourier access and the hypotheses of the three-dimensional corollary to Proposition A. Write $\norm{\cdot}_r$ locally for the homogeneous $\dot H^r$ norm. Assume in addition $\lambda=\nu-72M>0$, put $c=1-32M/\nu$, $g_*=F/\nu$, and denote the nonlinear Galerkin solutions at cutoffs $N\ge H\ge1$ by $U,V$, using projections of the same initial data and force. We claim
\begin{align}
 \sup_{t\ge0}\norm{U(t)-V(t)}_0^2
 &\le\frac{M^2+C_{\rm high}}{H+1},\label{eq:coarse}\\
 C_{\rm high}&=\frac{(72M)^2}{\lambda\nu}
 \left(\frac{M^2}{c}+\frac{g_*^2\nu}{\lambda c^2}\right).\nonumber
\end{align}
This bound compares two nonlinear discretizations directly, with no appeal to continuum regularity beyond the data norms.

First, for mean-zero vector fields $a,b$ we have
\begin{equation}
 \norm{a\otimes b}_{L^2}\le 36\norm a_1\norm b_{1/2},
\end{equation}
where the tensor on the left is pointwise. To see this, split the Fourier series into shells $2^j\le |p|_\infty<2^{j+1}$ for $j\ge0$. A shell has at most $64\,2^{3j}$ modes. Young's convolution inequality for the $j,l$ pair gives the product of the two shell $L^2$ norms times $8\,2^{3\min(j,l)/2}$. Removing the Sobolev weights $2^j,2^{l/2}$ leaves coefficients $8\,2^{-(l-j)/2}$ for $j\le l$ and $8\,2^{-(j-l)}$ otherwise. Their sum over offsets is $8(3+\sqrt 2)<36$. Cauchy--Schwarz on the common shell index proves the estimate.

Put $h=(I-\Pi_H)U$ and $e=\Pi_H U-V$. Then $e(0)=0$, $\norm h_0^2\le M^2/(H+1)$ and $\norm h_1^2\le\norm U_{3/2}^2/(H+1)$. Testing the difference equation against $e$ removes the common force. Write the difference of the two flux tensors as $(e+h)\otimes U+V\otimes(e+h)$ and integrate the divergence by parts. Since $\norm U_{1/2},\norm V_{1/2}\le M$, the product bound gives
\begin{align}
 \tfrac12(\norm e_0^2)' +\lambda\norm e_1^2
 &\le 72 M\norm h_1\norm e_1,\\
 (\norm e_0^2)' +\lambda\norm e_0^2
 &\le (72M)^2\norm h_1^2/\lambda .
\end{align}
Equation~(\ref{eq:energy}) applied in the critical metric, with integrating factor $e^{-\lambda(t-r)}$, gives
\begin{equation}
 \nu\int_0^t e^{-\lambda(t-r)}\norm{U(r)}_{3/2}^2\,dr
 \le M^2/c+g_*^2\nu/(\lambda c^2).
\end{equation}
Combining the bounds and orthogonality of $h,e$ proves Eq.~(\ref{eq:coarse}).

For a detector of bounded physical $L^2$ norm, Cauchy--Schwarz now bounds the scalar error. At fixed absolute precision one can choose $H$ independently of $N$, using cutoff $\min(H,N)$. A classical solver with coefficient access can solve this smaller finite system to the remaining error budget at any fixed finite $T$. Its cost may be large in precision, horizon and physical parameters. This argument does not simulate a quantum state-preparation oracle classically, nor does it apply to arbitrary detectors bounded only in the dual critical norm.

\section{A finite check on the signal inequalities}
\label{app:finite}
Here we give sufficient sizes for the probability estimates used in Sec.~\ref{sec:hard}, not estimates of where one computer outperforms another. Set $g=m=10^j+1$ and use the fixed-shear input. Let $D_{\rm lead}$ be the signed main term in Eq.~(\ref{eq:response}) and let $R_o$ be the absolute value of Eq.~(\ref{eq:simplex}) with the simplex extended to the orthant, divided by $|D_{\rm lead}|$. This ratio is rational. Put $G_s=\prod_{i=1}^s|\gamma_{-i}/\gamma_i|$ and $x=2A_c(s+1)/p<1$. Then
\begin{align}
 |D_s^{(0)}/D_{\rm lead}|&\ge R_o(1-2/p^2),\nonumber\\
 \frac{\|\text{longer linear paths}\|_{L^2(\mathbb P)}}{\epsilon_{m,p}}
 &\le49 R_o(1+G_s)\frac{x^2}{1-x}.
 \label{eq:finitepaths}
\end{align}
This time the longer paths include returns from $s$. The preceding counting argument uses the orthant in the numerator. Every coefficient $\widehat Z_t$ has second moment at most $2305/B_0$ for equal cells and $\sqrt{2305}<49$. Also $\epsilon_{m,p}=B_c|D_{\rm lead}|/(2\sqrt{B_0})$.

For $t$ in the centered cube, each noncentral sideband has length at least $h|t|_\infty/2$, with no wrap since $|k_s|_\infty<h/2$. Summing its squared velocity multiplier gives
\begin{align}
 \mathbb E\|w(0)\|_2^2
 &\le \frac{B_c^2}{2B_0}
 \left(\frac{2305}{|k_s|^2}+\frac{4S_d}{h^2}\right),\nonumber\\
 S_2&=8[1+3(j+1)],\quad S_3=13(m-1).
\end{align}
Indeed nonconstant coefficients have second moment at most $1/B_0$. The bounds count $8l$ or at most $26l^2$ sites on shell $l$ and use $\log m\le 3(j+1)$. In Eq.~(\ref{eq:rem}), keep the bound $2+2ap+a^2p^2$ for the squared source wave number on a walk of length $a$. With $y=2A_c/p$, summing the exponential series gives
\begin{equation}
 |\mathcal R|\le e^{2A_c+y}
 [2+2py+p^2(y+y^2)]\|w(0)\|_2^2.
\end{equation}
All acceptance checks can use rational arithmetic by bounding $e^{2A_c+y}\le(1-2A_c-y)^{-1}$ and $e^{-2}>1/8$ in the last ratio.

For $(d,r,p)=(2,2,3)$ and $j=8$, the two right sides of Eq.~(\ref{eq:finitepaths}) are $1.4$ and less than $0.0154$. The expectation of $|\mathcal R|$ divided by $\epsilon_{m,p}$ is below $0.0128$. Thus the transfer exceeds $0.9$ of the leading magnitude and the two error probabilities are each below $1/36$. Together with the sign-average bound, these suffice at $n\simeq2.25\times10^{18}$ and $\epsilon_{m,p}\simeq2.55\times10^{-16}$. This precision belongs to Eq.~(\ref{eq:precision}), below the interval of Table~\ref{tab:access}. The calculation checks inequalities without allocating a flow of this size. The sufficient size can greatly overestimate what the sign test needs.

\clearpage
\endgroup

\onecolumngrid
\counterwithout*{equation}{section}
\setcounter{section}{0}
\setcounter{subsection}{0}
\setcounter{equation}{0}
\setcounter{figure}{0}
\setcounter{table}{0}
\renewcommand{\theHsection}{sup.\arabic{section}}
\renewcommand{\theHequation}{sup.\arabic{equation}}
\renewcommand{\theHfigure}{sup.\arabic{figure}}
\renewcommand{\theHtable}{sup.\arabic{table}}
\renewcommand{\theequation}{S\arabic{equation}}
\renewcommand{\thefigure}{S\arabic{figure}}
\renewcommand{\thetable}{S\arabic{table}}
\renewcommand{\citenumfont}[1]{S#1}
\renewcommand{\bibnumfmt}[1]{[S#1]}
\phantomsection
\label{sup:start}
\pdfbookmark[0]{Supplemental Notes}{supplement}
\begin{center}
  {\large\bfseries Supplemental notes on dissipation-weighted Carleman simulation\par}
  \medskip
  \begin{minipage}{0.88\textwidth}
    \small
    We give the constant-force construction, a stiff two-variable test and examples illustrating how different input oracles can change the complexity of nonlinear evolution. The notation and result numbering are local. The main article proves the stronger input-query bound for its unforced fluid task. The hard trajectory and Forrelation examples below are independent controls. The last appendix derives a comparable query count using unrestricted precomputation.
  \end{minipage}
\end{center}
\medskip
\twocolumngrid
\emergencystretch=1.1em
The scalar metric comparison in Ref.~\cite{sup:jennings} for $f=0$ is
\begin{equation}
R_P=\norm{B}_{P\otimes P\to P}\norm{u_0}_P/(-\mu_P(A)),\qquad\mu_P(A)<0 .
\label{sup:eq:RP}
\end{equation}
\setlength{\abovedisplayskip}{7pt plus 2pt minus 4pt}
\setlength{\belowdisplayskip}{7pt plus 2pt minus 4pt}
\section{Dissipation in the interacting directions}
We first give a sufficient condition for a general forced problem. Work in fixed energy coordinates, with
\begin{align}
 \dot u&=Au+B(u\otimes u)+f, \\
 D&=-(A+A^\dagger)/2\succeq\delta I,\qquad \delta>0 .
\end{align}
Here $A,B,f$ are constant. Replace $B$ by its restriction after orthogonal symmetrization of its two inputs, which leaves the vector field unchanged. A Lyapunov change of variables $v=P^{1/2}u$ is permitted before applying the result, provided all data, norms, and readout are transformed consistently. Define
\begin{align}
 \overline D_2&=(D\otimes I+I\otimes D)/2,\\
 b&=\norm{D^{-1/2}B\overline D_2^{-1/2}},&
 g&=\norm{D^{-1/2}f}/\sqrt\delta,\nonumber\\
 q(r)&=br+g/r .\label{sup:eq:direction}
\end{align}
The normalization of a coupling uses both its output dissipation and the mean dissipation of the two input legs. It always yields $b\leq\norm{B}/\delta$ and $g\leq\norm{f}/\delta$. The inequality $b\le b_*$ is equivalent to $B^\dagger D^{-1}B\preceq b_*^2\overline D_2$ by congruence. Local structure can make this test substantially cheaper than forming any lift.

\textbf{Theorem 1 (uniform finite sections).}
Suppose there exist $0<M<s$ with
\begin{equation}
 \norm{u(0)}\leq M,\quad q(M)<1,\quad
 \kappa=1-q(s)>0. \label{sup:eq:test}
\end{equation}
Let $G_K$ denote the finite Carleman generator on the direct sum of symmetric sectors with coordinates
\begin{equation}
 y_k=\frac{u^{\otimes k}}{\sqrt{k}\,s^k},\qquad 1\le k\le K .
\end{equation}
Keep $f/s$ as a source in sector one and omit sector $K+1$. Write $\widehat u_K=s\widehat y_1$ for the physical output with exact initial sectors. Then
\begin{align}
 \norm{e^{tG_K}}&\le e^{-\kappa\delta t},\nonumber\\
 \sup_{t\ge0}\norm{u(t)-\widehat u_K(t)}
   &\le C (M/s)^K,\label{sup:eq:bound}\\
 C&=\frac{bs}{\sqrt\kappa}
 \left(\frac{M^2}{1-bM}+
 \frac{g^2}{\kappa(1-bM)^2}\right)^{1/2}.\nonumber
\end{align}
For $b>0$ the scale test is feasible precisely when $4bg<1$ and $\norm{u(0)}<r_+=(1+\sqrt{1-4bg})/(2b)$. Indeed, $q(r)<1$ holds strictly between the two roots, with the smaller root zero when $g=0$. This equivalence concerns the test alone. For $b=0$ the first sector is exact.

\textit{Proof.} Write $m=\norm{u}$ and $E=u^\dagger D u$. Cauchy--Schwarz and $\norm{\overline D_2^{1/2}u^{\otimes2}}=m\sqrt E$ give
\begin{equation}
 \tfrac12(m^2)'\leq -(1-bm) E+g\sqrt{\delta E}.
 \label{sup:eq:energy}
\end{equation}
At $m=M$ the right side is at most $-[1-q(M)]E<0$. The ball is invariant and the solution is global.

On sector $k$ put $D_k=\sum_{j=1}^k D^{(j)}$ and $E_k(v)=\langle v_k,D_k v_k\rangle$. For a symmetric vector, the energy on any one leg is $E_k/k$. The same identity holds for the average on two distinct legs. Differentiation gives an upper block acting by $B$ on two legs followed by orthogonal symmetrization, with coefficient $s\sqrt{k(k+1)}$. Its bilinear form between sectors $k$ and $k+1$ is bounded by
\begin{equation}
 sb\sqrt{k(k+1)}\sqrt{E_k/k}\sqrt{E_{k+1}/(k+1)}
 =sb\sqrt{E_kE_{k+1}}.
\end{equation}
The lower block from sector $k-1$ inserts $f$ with coefficient $\sqrt{k(k-1)}/s$. Pair the insertion with $D^{-1/2}f$ and use $\norm{v_{k-1}}\leq\sqrt{E_{k-1}/[(k-1)\delta]}$ on the remaining legs. This gives $(g/s)\sqrt{E_kE_{k-1}}$. The linear diagonal contributes $-\sum_k E_k$. Summing adjacent products and using $2ab\le a^2+b^2$ yields
\begin{equation}
 \operatorname{Re}\langle v,G_Kv\rangle\leq-\kappa\sum_{k=1}^K E_k(v)
 \le -\kappa\delta\norm v^2 .
 \label{sup:eq:numerical}
\end{equation}
The semigroup bound follows. No decay estimate on the full unsymmetrized complement has been assumed.

For the error $e=(y_1,\ldots,y_K)-\widehat y$, only the omitted upper block remains as a source. Applying the previous bound with Young's inequality gives
\begin{equation}
 (\norm e^2)'\leq-\kappa\delta\norm e^2+
  \frac{(bs)^2}{\kappa}E_{K+1}(y).
\end{equation}
Exactly $E_{K+1}(y)=s^{-2}(m/s)^{2K}E$. Set $c=1-bM>0$. Eq.~(\ref{sup:eq:energy}) gives $(m^2)'\leq-c E+g^2\delta/c$. Integrating against $w(t')=e^{-\kappa\delta(t-t')}$ over $[0,t]$ and using
$-\int_0^t w(m^2)'\,dt'\leq M^2$ by parts, we obtain
\begin{equation}
 \int_0^t w E\,dt'\le M^2/c+g^2/(\kappa c^2).
\end{equation}
Since $e(0)=0$ and the output error is bounded by $s\norm e$, this proves Eq.~(\ref{sup:eq:bound}).\hfill$\square$

For a fixed feasible pair an absolute tolerance $\epsilon$ follows by taking $K\ge\max\{1,\lceil\log(C/\epsilon)/\log(s/M)\rceil\}$ for $C>0$. As the interval collapses, the prefactor and the inverse logarithmic gap can both grow.

\subsection{Comparison with the scalar criterion}
Fix $P$ and apply Theorem 1 after the change of variables above, with $\delta=-\mu_P(A)$. For $m_0=\norm{u_0}_P>0$ the scalar sufficient condition of the form in Ref.~\cite{sup:jennings}, Eq.~(3.16), implies
\begin{equation}
 q(m_0)\le
 \frac{\norm{B}_{P\otimes P\to P}m_0+\norm{f}_P/m_0}{\delta}<1 .
\end{equation}
By continuity $M=m_0$ and some $s>M$ then work. The proof of Theorem 1 also allows $M>m_0$ when forcing dominates at the initial scale. All comparisons below keep the equilibrium origin fixed in the unforced system.

There is a partial converse for stability of the lift. Put $\mathcal D=\bigoplus_{k=1}^K D_k$ and $\widetilde B=D^{-1/2}B\overline D_2^{-1/2}$. For $f=0$, the Hermitian part of $\mathcal D^{-1/2}G_2\mathcal D^{-1/2}$ equals
\begin{equation}
 \begin{pmatrix}-I&s\widetilde B/2\\
 s\widetilde B^\dagger/2&-I\end{pmatrix}.
\end{equation}
The largest eigenvalue is $-1+sb/2$ since $D_2=2\overline D_2$. Thus $sb\le 2$ is necessary for dissipativity even at order two. Conversely $sb<1$ suffices at all orders by Eq.~(\ref{sup:eq:numerical}), independently of initial data. For a sequence of unforced systems, bounded $b$ is therefore equivalent to the existence of \emph{some} common $s>0$ and $\kappa>0$ with $\operatorname{Re}\langle v,G_Kv\rangle\le-\kappa\langle v,\mathcal D v\rangle$ for every system and order. A given initial field must still fit inside the scale for the approximation estimate. This equivalence is specific to the stated sector weights.

\begin{table}[tbp]
\caption{Two-way coupling at $L=100$. The last column compares against a Radau integration on a grid of observation times.}\label{sup:tab:stiff}
\begin{ruledtabular}
\begin{tabular}{rrrr}
$K$&$-\mu_2(G_K)$&Uniform bound&Sampled maximum\\
\hline
2&0.909&$7.17\,10^{-1}$&$2.15\,10^{-2}$\\
4&0.896&$2.04\,10^{-1}$&$2.08\,10^{-3}$\\
6&0.895&$5.80\,10^{-2}$&$2.20\,10^{-4}$\\
10&0.895&$4.70\,10^{-3}$&$2.82\,10^{-6}$\\
14&0.895&$3.80\,10^{-4}$&$4.15\,10^{-8}$\\
\end{tabular}
\end{ruledtabular}
\end{table}
\subsection{A coupled stiff example}
Let $D=\mathrm{diag}(1,L)$, $A=-D+0.75\left(\begin{smallmatrix}0&-1\\1&0\end{smallmatrix}\right)$, $f=(0.06,0.35)^\top$, $u_0=(0.64,0.48)^\top$, and
\begin{equation}
 B(u\otimes u)=
 \begin{pmatrix}0.4\sqrt L\,u_2^2\\0.55 L u_1u_2\end{pmatrix}.
\end{equation}
Here $b=\max(0.4,0.55\sqrt{L/(1+L)})$ and $g=\sqrt{0.06^2+0.35^2/L}$. At $L=100$, $\norm{B}\norm{u_0}+\norm{f}/\norm{u_0}=31.56$ in units of the weakest damping. Yet $M=0.8$ and $s=1.5$ give $q(M)=0.525$ to three decimals and $\kappa\simeq0.133$. All-time error $10^{-3}$ is certified at order 13. Table~\ref{sup:tab:stiff} reports sampled errors on $[0,20]$. Direct application of the unpreconditioned generator still carries the stiffness scale.

\section{Notation for the Fourier example}
\textbf{Lemma S.} In the notation of the main article the weighted two-leg coupling in three dimensions at $\sigma=1/2$ obeys $b_N\le32/\nu$. For convenience we recall the definitions and the bound used below.
Consider mean-zero incompressible Navier--Stokes on a $2\pi$-periodic box in $d=2,3$. Use the Fourier series convention $u(x)=\sum_k u_k e^{ik\cdot x}$ and retain $0<|k|_\infty\le N$. Let $P_k=I-kk^\top/|k|^2$ be the Leray projector. The retained transverse velocities satisfy
\begin{equation}
 \dot u_k=-\nu|k|^2u_k-iP_k\sum_{p+q=k}(k\cdot u_p)u_q+f_k .
\end{equation}
We use exact Galerkin convolution without aliasing. Write $v_k=|k|^\sigma u_k$ with $\sigma\ge0$ and $|\cdot|$ the Euclidean norm. The physical state norm in these coordinates is the homogeneous Sobolev norm. Here $D_k^{\rm mode}=\nu|k|^2 I$ and $\delta=\nu$. Let $b_N$ be Eq.~(\ref{sup:eq:direction}) for the symmetrized advective nonlinearity in these coordinates.

\textit{Proof.} The ordered input pair $(p,q)$ feeds only $k=p+q$. Up to a phase, the symmetrized output on polarizations $a\perp p$ and $c\perp q$ is
\begin{equation}
 \frac{|k|^\sigma}{|p|^\sigma|q|^\sigma}
 P_k\frac{(k\cdot a)c+(k\cdot c)a}{2}.
\end{equation}
Contraction with a unit vector on one leg has operator norm one before transverse projection. Thus the symmetrized angular map, after removing $|k|$, has operator norm at most one. Orthogonality of input sets for distinct outputs and Cauchy--Schwarz give
\begin{align}
 \nu^2 b_N^2&\le 2\sup_{k\ne0} S_\sigma(k),\\
 S_\sigma(k)&=\sum_{p+q=k}
 \frac{|k|^{2\sigma}}{|p|^{2\sigma}|q|^{2\sigma}(|p|^2+|q|^2)}.
 \label{sup:eq:lattice}
\end{align}
The zero modes are excluded and extending the sum to the infinite lattice only enlarges it. By symmetry restrict to $|p|\le|q|$ and double. Since $|k|\le2|q|$, the sum is at most $2^{2\sigma}\sum_{p\ne0}|p|^{-2\sigma-2}$, finite for $2\sigma+2>d$.

For $d=3,\sigma=1/2$, let $r=|k|\ge1$. In the restricted sum with $|p|\le r$ we have $|q|\ge r/2$, so each term is at most $8/(r^2|p|)$. There are $24j^2+2\le26j^2$ sites at $|p|_\infty=j$. This part is bounded by 208. For $|p|>r$ each term is at most $r/(2|p|^4)$ and $|p|_\infty>r/\sqrt3$. Using $\sum_{j>x}j^{-2}\le2/x$ for $x>0$ gives a bound of $26\sqrt3$. Including both orderings and the factor two in Eq.~(\ref{sup:eq:lattice}) yields $\nu b_N\le2\sqrt{208+26\sqrt3}<32$.

\hfill$\square$

\textbf{Corollary.} In three dimensions let $m_0=\norm{u_0}_{\dot H^{1/2}}$ and $F=\norm{f}_{\dot H^{-1/2}}$, with a time-independent solenoidal force. If there are $m_0\le M<s$ such that
\begin{equation}
 32r/\nu + F/(\nu r)<1\qquad (r=M,s),
\end{equation}
Theorem 1 gives the same order bound at every cutoff, using $32/\nu$ and $F/\nu$ in place of $b$ and $g$. Indeed spectral projections decrease both norms. In the unforced case $32m_0<\nu$ suffices. The constant is intentionally conservative. The statement compares each finite section with its corresponding Galerkin dynamics. It does not bound spatial discretization error. The linear operator scale still grows as $\nu N^2$ and the physical size of a high-Reynolds-number input can violate the test by a large factor. 
\subsection{Data for the degree and sampling comparison}
Consider $\nu=1$, $d=3$, $f=0$, and
\begin{equation}
 u_*=a(\cos y,\cos z,\cos x),\qquad
 a=0.01\sqrt{2/3}.
 \label{sup:eq:cyclic}
\end{equation}
Both $\norm{u_*}_2$ and $\norm{u_*}_{\dot H^{1/2}}$ equal $m=0.01$.

\section{Estimating a terminal observable}
We specialize to $A=-D$, with $D$ positive definite, and a constant force. Suppose Eq.~(\ref{sup:eq:test}) holds. For $\norm\ell=1$ estimate $J=\operatorname{Re}\ell^\dagger u(T)$ with absolute error $\epsilon$. A bounded detector of another norm simply rescales the tolerance. In a Sobolev metric the detector must be expressed in the dual coordinates. Fix $K$ so that Eq.~(\ref{sup:eq:bound}) contributes at most $\epsilon/3$.

\subsection{Removing the largest diffusion rate from the inverse}
Write $w=s y$ for the retained linear variables, $P_1$ for extraction of the first sector, and $G=G_K$. Then $\dot w=Gw+P_1^\dagger f$. Define
\begin{equation}
 E=\mathcal D^{-1/2}(G+\mathcal D)\mathcal D^{-1/2}.
\end{equation}
The two off-diagonals separately have norms at most $sb$ and $g/s$ by the block estimates in Theorem 1. Each maps distinct sectors to distinct sectors. Hence $\norm E\le q(s)=1-\kappa$, a bound on the full operator, including its skew part. This step uses $A=-D$.

\textbf{Proposition S1 (preconditioned observable estimate).}
Assume a controlled block encoding of $E$ with scale $\alpha$ and its inverse circuit, meaning that its designated block equals $E/\alpha$. Assume coherent spectral arithmetic for $\mathcal D$, and phase-consistent controlled preparation and unpreparation of the normalized initial lift, first-sector $D^{-1/2}f$, and detector, with known norms. Omit zero vectors. Define
\begin{align}
 a_0&=s\left(\sum_{j=1}^K
 (\norm{u_0}/s)^{2j}/j\right)^{1/2},\qquad
 L=2e/\kappa^2,\nonumber\\
 W&=La_0+(1+L)2g/\kappa,\qquad Q=1+W/\epsilon.
\end{align}
With success probability at least $2/3$, a sufficient number of calls to the encoding and its adjoint is
\begin{equation}
 \widetilde O\big(Q^2(1+\alpha)/\kappa\big).
 \label{sup:eq:complex}
\end{equation}
There are $O(Q^2)$ state and detector calls and at most the order in Eq.~(\ref{sup:eq:complex}) of spectral arithmetic calls. Logarithms in precision, normalization and inverse margin are suppressed. The bit cost of spectral arithmetic and the cost of each oracle are separate. No measurement is needed during a propagation.

\textit{Proof.} A stationary particular solution and the homogeneous transient give
\begin{align}
 w_*&=\mathcal D^{-1/2}(I-E)^{-1}
 P_1^\dagger D^{-1/2}f,\nonumber\\
 w(T)&=e^{TG}w(0)+w_*-e^{TG}w_* .
 \label{sup:eq:stationary}
\end{align}
For $\xi\in\mathbb R$ put $z=1+i\xi$, and use principal square roots of commuting spectral functions,
\begin{align}
 F_\xi&=[T\mathcal D(zI+T\mathcal D)^{-1}]^{1/2},\nonumber\\
 J_\xi&=[|z|(zI+T\mathcal D)^{-1}]^{1/2},\\
 H_\xi&=I-F_\xi E F_\xi,\qquad
 Y_\xi=J_\xi H_\xi^{-1}J_\xi .\nonumber
\end{align}
Both diagonal factors are contractions. Thus $\sigma_{\min}(H_\xi)\ge\kappa$ uniformly in $T,\xi$ and the largest eigenvalue of $\mathcal D$. Factoring $zI-TG$ on the left and right by $(zI+T\mathcal D)^{1/2}$ yields
\begin{equation}
 Y_\xi=|z|(zI-TG)^{-1},\qquad \norm{Y_\xi}\le1/\kappa.
\end{equation}
The Laplace transform of $t e^{tTG}$ is $(zI-TG)^{-2}$. Inversion at $t=1$ therefore gives the absolutely convergent identity
\begin{equation}
 e^{TG}=\frac{e}{2}\,
 \mathbb E_{\xi\sim{\rm Cauchy}(0,1)}
 \big[e^{i\xi}Y_\xi^2\big].
 \label{sup:eq:inverse}
\end{equation}
The square allows the use of a probability density with finite total mass. No expansion in powers of a strictly upper triangular interaction is needed.

Encode $H_\xi$ and $I-E$ by a linear combination of blocks, padding their scale to $a=\max\{2,1+\alpha\}$. The normalized singular-value threshold is $\kappa/a\le1/2$. Singular value transformation of the adjoint with a bounded odd inverse polynomial~\cite{sup:qsvt} encodes their inverses with scale $2/\kappa$ using $O((1+\alpha)\kappa^{-1}\log(1/\eta))$ calls at normalized accuracy $\eta$ (up to logarithmic factors). Use adjoint orientation to interchange left and right singular vectors. Products use separate signal ancillas. As $\norm{\mathcal D^{-1/2}}\le1/\sqrt\delta$, a block preparing $w_*$ has scale $2g/\kappa$ including the source norm. Equation~(\ref{sup:eq:inverse}) costs scale $(e/2)(2/\kappa)^2=L$ per draw.

Choose the three terms in Eq.~(\ref{sup:eq:stationary}) with probabilities proportional to $La_0,2g/\kappa,2Lg/\kappa$, respectively. Incorporate the negative sign and the phase into a Hadamard test against $P_1^\dagger\ell$. In the ideal limit its signed outcome times $W$ has expectation $\operatorname{Re}\ell^\dagger P_1 w(T)$ and absolute value at most $W$. All projections are designated matrix elements, so no conditioning on a successful sector measurement occurs. If $W=0$ return zero.

For completeness, assign zero for $|\xi|>c Q$ with large enough absolute $c$. Its probability is at most $2/(\pi c Q)$. Since $\norm{Y'_\xi}\le1/\kappa+1/\kappa^2$ by differentiating the resolvent, the normalized oscillatory integrand is Lipschitz with constant $O(1+1/\kappa)$. Rounding $\xi$ on a grid of spacing $O(\kappa/Q)$ with small constant suffices. There are $O(Q^2/\kappa)$ bins including the tails. Rounding each cumulative bin probability to error $O(\kappa/Q^3)$ costs $O(\log(Q/\kappa))$ bits and gives total variation error $O(1/Q)$. Binary search with the Cauchy distribution function samples these bins without storing a table. Choose $\eta$ a sufficiently small constant times $\min\{\kappa/a,1/Q\}$ and implement each of the elementary oracle uses to error $O(1/Q)$ divided by the call count per test. Telescoping and the tail estimate then give bias at most $\epsilon/3$. Bounded-variable concentration gives sampling error at most $\epsilon/3$ with the stated confidence. This proves Eq.~(\ref{sup:eq:complex}). \hfill$\square$

\subsection{Constructing the required encoding}
The initial lift takes at most $K$ controlled preparations of $u_0/\norm{u_0}$ with a superposition of sector labels weighted according to $a_0$. Access to a circuit is essential here. Identical copies of an unknown state cannot in general implement this prescription.

If $\widetilde B$ has block scale $\alpha_B$, a sufficient scale for $E$ is
\begin{equation}
 \alpha=O\!\left(K(s\alpha_B+g/s)\right).
 \label{sup:eq:encoding}
\end{equation}
Indeed, up to the identity on spectator legs, the normalized upper block with its scalar coefficient removed factors as
\begin{equation}
 \left(\frac{D^{(1)}}{D_k}\right)^{1/2}
 (\widetilde B\otimes I)
 \left(\frac{\overline D_2^{(12)}}{D_{k+1}}\right)^{1/2}.
\end{equation}
Fractions denote commuting operators on each side. The outer factors are contractions. The lower block uses $(D^{(1)}/D_k)^{1/2}$ after insertion of $D^{-1/2}f$ and $D_{k-1}^{-1/2}$ on the remaining legs. Its scale before the scalar coefficient is at most $g$. The two scalar coefficients are bounded by $Ks$ and $K/s$ on retained transitions. Control on the sector index, then combine the two diagonals. Projecting before and after by the sector symmetrizers extends the interaction by zero off the valid subspace. The projectors are averages of permutations, implemented by preparing a uniform permutation label, permuting registers and unpreparing the label. This requires polynomial overhead in $K$ and $\log n$ using reversible permutations. One need not enumerate $K!$ terms.

\textbf{Proposition (critical Fourier encoding).}
For the three-dimensional system of Lemma S at $\sigma=1/2$, a block encoding of $\widetilde B$ with $\alpha_B=288\sqrt3/\nu$ can be built using a number of elementary operations polynomial in $\log N$ and $\log(1/\eta)$ at normalized accuracy $\eta$. We assume binary wave-number arithmetic and fixed known $\nu$.

\textit{Construction.} Use three Cartesian labels and include the Leray projections on each leg. At fixed output row $(k,l)$, $R=|k|$, each nonzero matrix element with input modes $p+q=k$ is bounded by
\begin{equation}
 \frac{1}{\nu}\sqrt{\frac{2R}{|p||q|(|p|^2+|q|^2)}}.
 \label{sup:eq:element}
\end{equation}
For dyadic $m=1,2,\ldots,2^{\lfloor\log_2 N\rfloor}$ (powers of two), define
\begin{equation}
 a_m=\min(m/R,\sqrt{R/m}),\qquad Z=\sum_m a_m^2\le10/3 .
\end{equation}
The bound follows from two geometric sums, bounded by $4/3$ and $2$. In the row preparation choose $m$ with amplitude $a_m/\sqrt Z$, either ordering with equal weight, an integer vector uniformly in $[-2m,2m)^3$, and two Cartesian input labels uniformly. Compute the other vector by subtraction. Keep a success flag only when the sampled vector is the smaller in maximum norm (ties assigned to the first leg), its maximum norm lies in $[m,2m)$, and both inputs are retained. A valid ordered pair has a unique generating label and proposal amplitude
\begin{equation}
 \pi_{k,p,q}=\frac{a_m}{3\sqrt{2Z}(4m)^{3/2}} .
\end{equation}
For $m\le R$, one length is at least $R/2$ and both are at least $m$, giving $4/(\nu R\sqrt m)$ in Eq.~(\ref{sup:eq:element}). For $m>R$ the bound is $\sqrt R/(\nu m^2)$. In either case the element divided by $\pi_{k,p,q}$ has magnitude at most $288/\nu$.

Use a controlled rotation and phase to multiply the success amplitude by the conjugate matrix element divided by $(288/\nu)\pi_{k,p,q}$. The ordering and shell can be uncomputed on success. In the column preparation there is a unique possible $k=p+q$, with uniform amplitude $1/\sqrt3$ on each output label. Use orthogonal failure flags in the two preparations, and retain the row and column indices in their common success space. Their overlap equals the desired matrix element divided by $\alpha_B$. This is a rectangular block encoding after padding. The $O(\log N)$ shell amplitudes can be prepared by successive rotations. Projectors, sums of squares, complex phases and rotation ratios use reversible arithmetic at polynomial bit cost. All nonzero lengths are at least one and all denominators and inverse proposal amplitudes are bounded by polynomials in $N$ up to fixed constants. Approximating the normalized amplitudes uniformly, including clipping a rounded rotation ratio at one, therefore needs only $O(\log(N/\eta))$ bits up to constant factors. \hfill$\square$

\subsection{Interpretation and checks}
For fixed small data with a common margin, viscosity and absolute tolerance, the query bound has no power of the Fourier cutoff. Gate cost is polynomial in $\log N$ if the initial field, force and detector in the stated coordinates have comparably efficient circuits and known norms, and the time and spectral parameters have appropriate binary descriptions. The weighted interaction encoding uses arithmetic on wave numbers, without a table of all pairs. This removes a potential dependence on the number of inputs per output. It does not remove dependence on $\kappa$, $\epsilon$, $K$, data loading or a small signal in a relative-error task. The conservative constants make Eq.~(\ref{sup:eq:complex}) unsuitable as a practical gate forecast.

As a check on signs, scales and forcing, we removed the skew part of the two-variable example, used $K=4$, $L_{\rm stiff}=10,100,1000$, $T=10^{-3},1/2,10$, and detector $(0.6,0.8)$. Across these nine cases $\norm G$ ranged from $40.39$ to $4000.32$ while $\norm E$ stayed between $0.789$ and $0.825$. Classical oscillatory quadrature of Eq.~(\ref{sup:eq:inverse}) in Eq.~(\ref{sup:eq:stationary}) agreed with a direct matrix exponential to within $3.9\times10^{-14}$ in the measured scalar. These checks test the matrix identities. They do not estimate quantum gate errors or demonstrate a speedup.

For example, on Eq.~(\ref{sup:eq:cyclic}) take a unit detector in the energy coordinates and $\epsilon=10^{-8}$. Use the proved $b\le32$ throughout. With $s=0.025$ the allocation $\epsilon/3$ to truncation requires $K=18$ in our sufficient bound and yields $Q^2\simeq2.01\times10^{16}$. Increasing $s$ to $0.027$ lowers this order to $17$ but raises $Q^2$ to $9.29\times10^{16}$ because the margin decreases. This factor enters a sufficient sampling bound. Actual shot counts may differ. Minimizing the certified degree alone can be counterproductive.

There is a further limitation even if all arithmetic is cheap. Under the same three-dimensional assumptions with $72 M<\nu$, an appendix to the main article bounds the $L^2$ difference between the full nonlinear discretization and a coarser one by $O((H+1)^{-1/2})$, uniformly for every larger cutoff $N$ and time. Thus for a fixed physical $L^2$ detector, fixed precision and horizon, efficient classical access to the Fourier coefficients of the initial data, force and detector also permits cost independent of $N$, apart from addressing. This comparison does not presume that the two access models are interchangeable.

For general $A$ the skew part can be expensive. Appendix~\ref{sup:app:lchs} gives an alternative retaining the generator scale. Appendix~\ref{sup:app:forr} illustrates why even a genuine oracle separation can have little bearing on fluid propagation.

\section{A worst-case obstruction with isotropic damping}
The main article gives examples where large scalar ratios coexist with a common small order. For a single damping rate, we examine how closely a worst-case obstruction can approach the sufficient threshold. Liu \emph{et al.} gave a construction at $R\ge\sqrt{2}$~\cite{sup:liu}. An \emph{et al.}~\cite{sup:an}, Theorem 5.1(i), give an exponential input-preparation lower bound for the normalized output state at this threshold. Here we obtain matching preparation and ordinary truncation costs on bounded promise trajectories at each fixed $R>1$. The statistic below is normalized, whereas Proposition S1 treats an unnormalized linear output. The hard family also has a constant gap in the linear observable $x(T)$.
Let $u=(x,y,z)^\top\in\mathbb R^3$ obey
\begin{equation}
 \dot u=-u+B(u\otimes u),\qquad \norm{u(0)}=R,\quad\norm{B}=1.
\end{equation}
The coefficients, norm, horizon, and the two possible initial vectors are public. The unknown label is accessible only through a unitary $U$ with $U\ket{0}=u(0)/R$. Its inverse and controlled versions are allowed. Query complexity is worst case over unitary extensions. The target is the real number
\begin{equation}
 J(u)=y^2/\norm{u}^2
\end{equation}
at time $T$, estimated with success probability at least $2/3$. Each input specifies one deterministic trajectory. We use a family of inputs depending on $T$.

Standard Carleman order $K$ retains the ordered powers $u^{\otimes k}$, $1\leq k\leq K$, with the coupling to degree $K+1$ deleted. We compute $J$ on the first block of the resulting solution. This fixes the numerical procedure independently of any quantum implementation.

\subsection{A two-input promise}
\textbf{Proposition S2 (a promise pair at every fixed $R>1$).} For every fixed $R>1$, the following sparse quadratic equation and promise pair require $\Theta_R(e^T)$ initial-state queries for error $0.04$ as $T\to\infty$. The smallest standard order meeting the same accuracy on both inputs grows as $\Theta(e^T)$.
\begin{align}
 \dot x&=-x+x^2,&\dot y&=-y+\tfrac43xy,&\dot z&=-z. \label{sup:eq:ode}
\end{align}
Set $h=e^{-T}$, $a\in\{1,15\}$ and
\begin{align}
 x_a&=(1+ah)^{-1},\quad y_0=h^{1/3},\\
 z_a&=(R^2-x_a^2-h^{2/3})^{1/2},\quad
 u_{a,0}=(x_a,y_0,z_a)^\top .
\end{align}
Take $T$ large enough that $h^{2/3}<R^2-1$. The nonzero entries of $B$ are $B_{x,xx}=1$ and $B_{y,xy}=B_{y,yx}=2/3$. Its nonzero rows are orthogonal with norms $1$ and $2\sqrt{2}/3$. Thus the norm ratio is exactly the prescribed $R$. The third component equalizes the known input norms without affecting the other two equations. Constants in the input bound need not be uniform as $R\downarrow1$.

\textit{Trajectories.} Put $s=e^{t-T}$. Integration gives
\begin{align}
 x(t)&=(1+as)^{-1},\nonumber\\
 y(t)&=s^{1/3}\left(\frac{1+ah}{1+as}\right)^{4/3},\qquad z(t)=z_ae^{-t}.
 \label{sup:eq:sol}
\end{align}
Both $x$ and $z$ are bounded, and $s^{1/3}/(1+as)^{4/3}$ has its maximum at $s=1/(3a)$. Hence the solutions are bounded uniformly in $T$ and $t\geq0$ for each fixed $R$, and tend to zero for $t\to\infty$ with the input fixed. On $0\le t\le T$, $x(t)\geq 1/16$. At $t=T$,
\begin{equation}
 J_a(T)\longrightarrow \frac{1}{1+(1+a)^{2/3}}.
 \label{sup:eq:J}
\end{equation}
The two limits are $0.38649$ and $0.13606$ to five decimal places. The gap exceeds $0.24$ for sufficiently large $T$.

\textit{Query lower bound.} The difference of the initial $x$ coordinates is $14h/[(1+h)(1+15h)]$. As $z_a\to\sqrt{R^2-1}>0$, rationalizing their difference gives
$\norm{u_{1,0}-u_{15,0}}=\Theta_R(h)$.
Choose an extension $U_1$. Take $U_{15}=V U_1$, where $V$ is the planar rotation taking the first normalized input to the second, extended by identity. Then
\begin{equation}
 \norm{U_1-U_{15}}=\norm{u_{1,0}-u_{15,0}}/R.
\end{equation}
Inverse and controlled queries have the same distance. Replacing the calls one at a time in an algorithm using $q$ queries bounds the distance of the purified final states by $q\norm{U_1-U_{15}}$. Deferring measurements also covers adaptive algorithms with bounded query count. Estimation to the stated tolerance distinguishes the cases with probability at least $2/3$ by thresholding. This requires trace distance at least $1/3$, hence $q=\Omega_R(h^{-1})$. For the matching upper bound, the initial basis probability $x_a^2/R^2$ has gap $\Theta_R(h)$. Amplitude estimation~\cite{sup:ae} identifies $a$ with $O_R(h^{-1})$ queries. The public formula then gives the answer. This upper bound is specific to the promise pair.

\subsection{Exact finite sections}
Introduce an amplitude $b$ multiplying the entire initial vector. In an unforced quadratic system the first block of the degree-$K$ lift equals the Taylor polynomial in $b$ at zero evaluated at one~\cite{sup:contour}. Indeed, the $j$th tensor power starts at degree $j$ in $b$. The differential hierarchy restricted to powers of $b$ up to $K$ therefore satisfies the same finite linear equations with the same initial data. This reasoning is local at $b=0$ and requires no prior convergence at $b=1$.

Write $c=4/3$, $q_a=x_a(1-h)$ and $p_a=1-q_a$. For scaled data Eq.~(\ref{sup:eq:ode}) gives
\begin{align}
 x(T;b)&=\frac{b h x_a}{1-bq_a},&
 y(T;b)&=\frac{b h y_0}{(1-bq_a)^c}.
\end{align}
In particular $p_a=(1+a)h/(1+ah)$. The finite section satisfies
\begin{align}
 \frac{x_K}{x(T)}&=1-q_a^K, &\frac{y_K}{y(T)}&=I_{p_a}(c,K),& z_K&=z_a h.
 \label{sup:eq:tail}
\end{align}
Here $I_p(c,K)=p^c\sum_{j=0}^{K-1}(c)_j(1-p)^j/j!$ is the regularized incomplete beta function and $(c)_j$ is a rising factorial. This is the cumulative probability through $K-1$ of a negative-binomial random variable with mean $c(1-p)/p$.

A small norm of the first block alone would be insufficient evidence of failure for a normalized statistic. Instead consider the ratio
\begin{equation}
 \frac{y_K}{x_K}=\frac{h^{1/3}}{x_a}
 \frac{\sum_{j<K}q_a^j (c)_j/j!}{\sum_{j<K}q_a^j}
 \leq \frac{e^{1/3}}{x_a}(h K)^{1/3}.
\end{equation}
The bound follows by taking logarithms of $\prod_{i=1}^j[1+1/(3i)]$. It forces $J(u_K)$ below the required range for $a=1$ whenever $Kh$ is sufficiently small. Conversely, for $K\ge C/h$, both relative tails in Eq.~(\ref{sup:eq:tail}) can be made arbitrarily small uniformly for large $T$ by choosing $C$ large. Use $q_a^K\le e^{-Kp_a}$ and Markov's inequality for the negative-binomial tail. Since the final norm is bounded below, this proves the order claim. \hfill$\square$

\begin{figure*}[tbp]
\includegraphics[width=.86\textwidth]{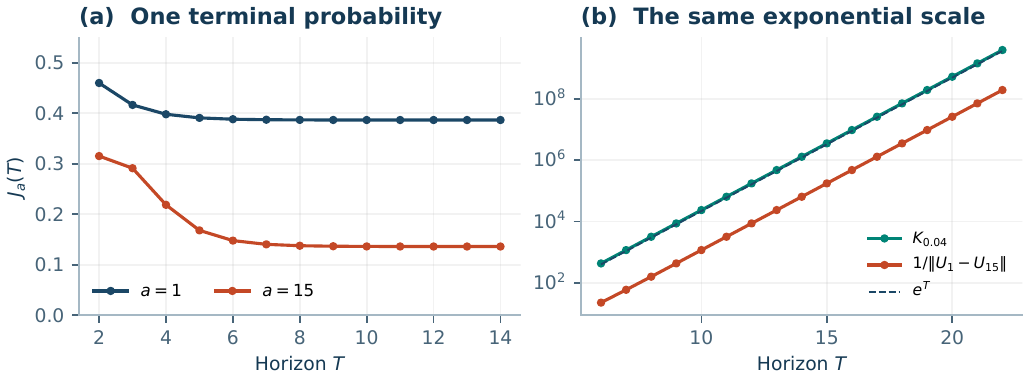}
\caption{Promise pair at $R=1.25$. (a) The terminal population separates at large $T$. (b) The smallest order attaining error $0.04$ on both inputs and the inverse distance of two explicit preparation unitaries. The latter use rotations in the plane of the first basis vector and each input. Both exhibit the predicted exponent. The plotted inverse distance is a sensitivity scale, independent of a particular quantum implementation.}
\label{sup:fig:res}
\end{figure*}

\textbf{Fixed-accuracy constant.} Set $Kh\to v>0$. The Laplace transform of $hN$ for the negative-binomial variable is
\begin{equation}
 \left[\frac{p_a}{1-q_a e^{-\xi h}}\right]^c
 \longrightarrow
 \left[\frac{1+a}{1+a+\xi}\right]^c.
\end{equation}
Thus $y_K/y(T)\to P(c,(1+a)v)$, the regularized lower incomplete gamma function. Also $x_K/x(T)\to1-e^{-(1+a)v}$. The limiting amplitude ratio becomes
\begin{equation}
 D_a(v)=(1+a)^{-1/3}
 \frac{P(c,(1+a)v)}{1-e^{-(1+a)v}}.
\end{equation}
The quotient is strictly increasing since it averages the increasing function $s^{c-1}/\Gamma(c)$ with exponential weights on an expanding interval. For finite $T$, $y_K/x_K$ is increasing by the weighted-average formula, and $z_K/x_K$ is decreasing. Hence $J(u_K)$ approaches $J_a(T)$ monotonically from below. The limit of $e^{-T}K_{0.04}$ is the larger of the two roots of
\begin{equation}
 \frac{D_a(v)^2}{1+D_a(v)^2}=\frac{1}{1+(1+a)^{2/3}}-0.04 .
\end{equation}
It is about $1.07505$ and comes from $a=1$. The curve describes truncation of the unnormalized vector followed by normalization. Directly expanding a normalized observable would define a different procedure.

\subsection{Scope of the boundary}
For a comparison at $R<1$, retain $-I$ and $\norm{B}=1$. The homogeneous coefficients obey $u_1(t)=e^{-t}u_0$ and
\begin{equation}
 u_n(t)=\int_0^t e^{s-t}\sum_{i+j=n}B(u_i(s)\otimes u_j(s))\,ds.
\end{equation}
Induction gives $\norm{u_n(t)}\le R e^{-t}[R(1-e^{-t})]^{n-1}$. The factor $n-1$ from the sum cancels on integrating $(1-e^{-s})^{n-2}e^{-s}$. The tail after order $K$ is bounded by
\begin{equation}
 R e^{-t}\,\frac{[R(1-e^{-t})]^K}{1-R(1-e^{-t})}.
\end{equation}
Moreover $\norm{u(t)}\ge R e^{-t}/[1+R(1-e^{-t})]$ follows from the radial differential inequality $\dot r\ge-r-r^2$. The relative error is at most $(1+R)R^K/(1-R)$ uniformly in time. These are approximation statements. They give no automatic bound on the cost of simulating the full lift.

At $R=1$ the estimate degenerates for long horizons. Our promise pair requires $R>1$, and does not settle the query problem at equality. Above one, one may also have exact order two, for example $\dot x=-x$, $\dot y=-y+x^2$. Thus the ratio gives only a worst-case diagnostic. For the difficult pair, the solutions pass near the unstable equilibrium $(1,0,0)$ for a time growing with $T$. This mechanism involves input sensitivity without chaos. The input promise gets finer as the horizon grows. A classical description exposing $a$ or random access to the bits of $x_a$ removes this oracle obstruction. A fixed input used for every horizon would give a different problem.

The distinction matters for fluids~\cite{sup:fluid}. A periodic lattice includes conserved modes and local tensor couplings, and continuum energy estimates impose additional structure. The construction does not imply a lower bound for a particular lattice, a Reynolds-number threshold, or a classical speed comparison. It establishes a failure mode even when output statistics, normal damping, bounded trajectories, and a finite terminal signal are all available.

\appendix
\renewcommand{\theHsection}{sup.app.\Alph{section}}
\renewcommand{\theHequation}{sup.app.\Alph{section}.\arabic{equation}}
\renewcommand{\theequation}{S\Alph{section}\arabic{equation}}
\section{Minimum order of a generated Fourier mode}\label{sup:app:mode}
The uniform bound is conservative for selected observables. Set $d=3$, $\nu=1$, $f=0$, $a=0.01\sqrt{2/3}$, and
\begin{equation}
 u_0=a(\cos y,\cos z,\cos x).
\end{equation}
This field is divergence free with $\dot H^{1/2}$ norm $0.01$. The corollary with $M=0.01$ and $s=0.025$ certifies uniform absolute field error below $10^{-8}$ at $K=16$. We show that at $T=1/2$ the same absolute tolerance for $J=\operatorname{Im}\widehat u_x(0,1,1)$ requires precisely order two of the ordinary first-block truncation for every $N\ge1$.

Use the Fourier sum norm $\|u\|_W=\sum_k\|u_k\|_2$. The norm of the bilinear Duhamel map on trajectories over this interval is bounded by
\begin{equation}
 L_T\le\int_0^{1/2}\sup_{r>0} r e^{-r^2t}\,dt=e^{-1/2}.
\end{equation}
This follows by convolution and the contraction of the Leray projection. Write $w=3a$ and use $L=e^{-1/2}$. The degree-$n$ homogeneous coefficient has trajectory norm at most $\mathcal C_{n-1}L^{n-1}w^n$ by induction on the binary convolution, with $\mathcal C_m$ the Catalan numbers. Hence the tail starting at degree $n$ is at most
\begin{equation}
 R_n=\mathcal C_{n-1}L^{n-1}w^n/(1-4Lw).
\end{equation}
A shift by $(\pi,\pi,\pi)$ changes the sign of the initial field but preserves the target mode. Odd degrees vanish there. The second-degree term is $J_2=-a^2 T e^{-2T}/4=-3.065662\ldots\times10^{-6}$. Even $R_4<4.28\times10^{-7}$ proves that the first-order prediction zero fails. Since $R_6<7.92\times10^{-10}$, order four suffices.

To sharpen the conclusion, define the ordered convolution without its phase as
\begin{equation}
 [X*Y]_k=\sum_{p+q=k}(k\cdot X_p)P_k Y_q .
\end{equation}
All sums respect the cutoff. Use $U=2\widehat u_0/a$, $V=U*U$, $Z=U*V+V*U$ and let $Z_m$ be $Z$ restricted to squared wave number $m$. For the $x$ component at $(0,1,1)$, $V$ gives one, $V*V$ gives zero, and $U*Z_m+Z_m*U$ gives $4$ at $m=1$, $\mathbf 1_{N\ge2}$ at $m=5$, and zero otherwise. These finite identities follow by substitution of the six signed coordinate wave numbers. The supplied rational enumeration checks $N=1,2,3,4$ exactly, covering all larger cutoffs since degree four cannot access higher wave numbers. All nonzero entries of $V$ have squared wave number two. With $h_m(t)=\int_0^t e^{-m(t-v)}v e^{-3v}\,dv\le t^2/2$, the fourth contribution is
\begin{align}
 J_4^{\rm term}&=(a/2)^4\int_0^T e^{-2(T-t)-t}\nonumber\\
 &\ \times[4h_1(t)+\mathbf 1_{N\ge2}h_5(t)]\,dt .
\end{align}
It is bounded by $5(a/2)^4/48<3\times10^{-11}$. Adding $R_6$ proves an error below $8.22\times10^{-10}$ already at order two. This is a weak-data, finite-time result. The same sparse convolution permits a constant-size classical evaluation of this mode under the promise, removing any inference of quantum speedup.

\section{A direct method for general damping}\label{sup:app:lchs}
This appendix uses local definitions of $a_0,W,H$ for the original $y$ variables. The general setting of Theorem 1 permits a skew-adjoint part in $A$.
Take a linear readout $J=\operatorname{Re}\ell^\dagger u(T)$ with $\norm{\ell}=1$. The goal is absolute error $\epsilon$. For $K$ chosen so Eq.~(\ref{sup:eq:bound}) contributes at most $\epsilon/3$, put
\begin{align}
 a_0&=\left[\sum_{j=1}^K\frac{(\norm{u_0}/s)^{2j}}{j}\right]^{1/2},
 \quad \rho=\kappa\delta,\\
 W&=s a_0+\norm f/\rho,\\
 H&=\min\{T,\rho^{-1}\log(1+3W/\epsilon)\}.
\end{align}
The variation-of-constants formula allows us to drop the initial term when $T>H$ and retain only the last $H$ units of forcing. The discarded contribution is at most $W e^{-\rho H}\le\epsilon/3$ when the cutoff is active. This is a terminal-observable algorithm. Its guarantee does not extend directly to relative error in a decaying signal.

Assume phase-consistent controlled preparation and unpreparation of the normalized initial sectors, the source in sector one and the detector, with known norms. A superposition of sector labels followed by controlled preparations of up to $K$ copies implements the first task given a preparation oracle. Omit zero sources. Assume controlled block encodings of $G_K$ and its adjoint with normalization $\Lambda_K$ on a reducing symmetric subspace, or of a dissipative extension to all registers. With efficient encodings of $A,B,f$, sectorwise symmetrization by averaging permutations, padded legs, and selection of the three block diagonals suffice. A dissipative extension is $\Pi G_K\Pi$ with zero on the orthogonal complement, where $\Pi$ projects onto valid symmetric sectors. An average of permutations can be implemented by preparing a uniform permutation register, applying the permutation, and undoing the preparation. This costs polynomially many gates in $K$ and $\log n$ at fixed accuracy. The scale can be bounded by a polynomial in $K$ times the input block scales for $A,sB,f/s$. Efficiently encoding a change of metric remains a separate requirement.

Write $G_K=-L-iH_0$ with $L\succeq0$, $H_0$ Hermitian. Linear combination of Hamiltonian simulations~\cite{sup:lchs} gives for $t\ge0$
\begin{equation}
 e^{t G_K}=\int_{\mathbb R}\frac{e^{-it(H_0+kL)}}{\pi(1+k^2)}\,dk .
\end{equation}
One may sample this integral classically outside each coherent run. Choose the initial or source contribution in proportion to its retained coefficient. For a source draw its age uniformly on $[0,H]$. For each term draw the Cauchy variable $k$ and use a Hadamard test for its unitary matrix element. All tests are terminal. The total coefficient is bounded by $W'=sa_0+H\norm f$. This avoids conditioning on success for the physical sector. The number of samples still depends on the desired absolute precision.

For specificity write $Q=1+W'/\epsilon$. Assign zero outside $|k|\le c_0 Q$ for a sufficiently large absolute $c_0$. The omitted probability is at most $2/(\pi c_0 Q)$. Use unitary, preparation, and quadrature errors $O(1/Q)$ with a sufficiently small constant. On the restricted domain, the matrix element is Lipschitz with constants $H\Lambda_K$ in $k$ and $(1+c_0Q)\Lambda_K$ in time. Rounding the random variables on sufficiently fine grids therefore costs logarithmic precision in the scale parameters. Standard block-encoded Hamiltonian simulation~\cite{sup:qsvt} and bounded-variable concentration give a conservative query bound at constant failure probability,
\begin{equation}
 \widetilde O\!\left(Q^2[1+Q\Lambda_K H]\right)
 \label{sup:eq:cost}
\end{equation}
in addition to $O(Q^2)$ preparation and detector calls. Logarithmic factors are suppressed. This deliberately simple sampling bound need not be optimal. With $K,Q,\Lambda_K H$ and all circuit costs polynomial in $\log n$ at fixed tolerance, the algorithm is efficient in dimension. Establishing a speedup requires an additional classical comparison.

\section{An inherited oracle separation}\label{sup:app:forr}
Here is one separation for an engineered quadratic system with feedback. Let $N=2^n$, $W_N$ the normalized Walsh transform, $f_1,g_1$ sign functions accessed by point oracles, $U=\mathrm{diag}(g_1) W_N$, and $\ell=N^{-1/2}\mathbf 1$. Consider real variables $p,F,Z$ with
\begin{align}
 \dot p&=-p+(\ell^\top Z)^2,\qquad \dot F=-F,\nonumber\\
 \dot Z&=-Z+p UF,\qquad
 (p,F,Z)_0=(1/2,f_1/(2\sqrt N),0).
\end{align}
The symmetrized quadratic map has norm one. Its scalar row has norm one, its other nonzero rows are orthogonal with norm $1/\sqrt2$ and disjoint from the scalar row. The ratio is $R=1/\sqrt2$. At $T=\log 2$ the observable $p(T)$ distinguishes the Forrelation promise~\cite{sup:forr}. Indeed set $v=1-e^{-t}$, $P=e^tp$, $Y=e^t\ell^\top Z$ and $\Phi=\ell^\top U f_1/\sqrt N$. Then
\begin{equation}
 P'=Y^2,\qquad Y'=\Phi P/2,\quad
 (P,Y)(0)=(1/2,0)
\end{equation}
where primes now denote $v$ derivatives. For $0\le v\le1/2$,
$1/2\le P\le C_0=R/(1-R/2)$ by comparison of the rescaled state norm with $r'=r^2$. Integration gives
\begin{equation}
 \frac{\Phi^2}{768}\le p(T)-1/4
 \le\frac{C_0^2\Phi^2}{192}.
\end{equation}
For $|\Phi|\le0.01$ the upper bound is below $10^{-6}$, while for $\Phi\ge0.6$ the lower bound exceeds $4.6\times10^{-4}$. Error $10^{-4}$ suffices. The uniform test with $M=1/\sqrt2$, $s=0.9$ gives a constant order independent of $N$. The input, detector, rank-one contraction and Walsh operations admit circuits polynomial in $n$, with a constant number of function queries at fixed tolerance. Every randomized point-query algorithm needs $\Omega(\sqrt N/\log N)$ queries by Ref.~\cite{sup:forr}. This example places a known hard correlation inside the vector field. A quantum algorithm can also estimate that correlation first and integrate two scalar equations. The separation is inherited from oracle access and does not exhibit an intrinsic speedup for local fluid propagation.

\section{A query comparison without an explicit lift}
\label{sup:app:trees}
For unforced dynamics, an analytic expansion yields the same query upper bound when arbitrary oracle-independent circuit synthesis is free. Take $A=-D$, $f=0$, with $D$, $B$, $T$ and the unit detector fixed independently of the unknown input. Assume coherent control of a unitary with column block $u_0/M$ and of its inverse. Suppose $4bM<1$, as in the small-data setting of the main article. For a trajectory of operators $X$ from a tensor power to the physical state space put
\begin{equation}
 \|X\|_*^2=\max\left\{\sup_{0\le t\le T}\|X(t)\|^2,
 \left\|\int_0^T X(t)^\dagger D X(t)\,dt\right\|\right\}.
\end{equation}
Use ordered binary trees with leaves $e^{-tD}$ and joins
\begin{equation}
 W(t)=\int_0^t e^{-(t-v)D}B(X(v)\otimes Y(v))\,dv .
\end{equation}
Leaves have norm at most one. Test the evolution of $W(t)z$ on an arbitrary unit tensor $z$ and apply Young's inequality to get
\begin{multline}
 \|W(t)z\|^2+\int_0^t\|D^{1/2}W(v)z\|^2\,dv\\
 \le b^2\int_0^t\|\overline D_2^{1/2}(X\otimes Y)z\|^2\,dv.
\end{multline}
The integral on the right is at most $\|X\|_*^2\|Y\|_*^2$. For example, bound $Y^\dagger Y$ by its uniform scalar upper bound times identity before integrating $X^\dagger D X\otimes Y^\dagger Y$. Exchange the factors for the other half. This works for entangled input vectors as well. Thus the sum of all degree-$l$ kernels has operator norm at most $\mathcal C_{l-1} b^{l-1}$, where $\mathcal C_j$ are Catalan numbers. The series converges absolutely on the initial ball and solves the integral equation by substitution.

In a query model one can precompute the resulting normalized detector row for each degree, then implement it as a block of a unitary. A test uses $l$ input columns and has scale at most $M(4bM)^{l-1}$. Assigning error and failure budgets proportional to $l^{-2}$ and applying amplitude estimation~\cite{sup:ae} gives $O(M/\epsilon)$ input calls for fixed margin. One may approximate the kernels to arbitrary prescribed accuracy by finite computations before observing the data. This argument gives no useful dimension dependence for the cost of computing or encoding the row. It explains why the main article separately proves a bound on additional gates and workspace.

\makeatletter
\let\thebibliography\NAT@thebibliography
\let\endthebibliography\endNAT@thebibliography
\makeatother

\end{document}